\documentclass{article}
\PassOptionsToPackage{mono,varqu,varl}{inconsolata}
\usepackage[preprint]{colm2026_conference}
\usepackage[utf8]{inputenc}
\usepackage[T1]{fontenc}

\usepackage{microtype}              \usepackage{amsmath,amssymb}
\usepackage{graphicx}
\usepackage{tikz}
\usepackage{xcolor}

\usepackage{natbib}                 \usepackage{doi}
\usepackage{xurl}                   
\usepackage{booktabs}               \usepackage{colortbl}               \usepackage{multirow}
\usepackage{makecell}               \usepackage{tabularx}
\usepackage{xltabular}              \usepackage{threeparttable}         \usepackage{placeins}               \usepackage{enumitem}               \usepackage{siunitx}                \usepackage{caption}
\usepackage{needspace}
\usepackage{flafter}                
\usepackage{hyperref}
\hypersetup{
  colorlinks = true,
  linkcolor  = accent,
  citecolor  = accent,
  urlcolor   = accent,
}
\usepackage[capitalize,noabbrev]{cleveref}   
\definecolor{accent}{HTML}{1F4E79}   \usepackage{listings}
\lstdefinestyle{paper-code}{
  basicstyle=\ttfamily\fontsize{9}{11}\selectfont,
  columns=fixed,basewidth={4.5pt,4.5pt},keepspaces=true,tabsize=2,
  literate={},showstringspaces=false,showspaces=false,showtabs=false,
  numbers=none,breaklines=true,breakatwhitespace=false,breakindent=2em,
  aboveskip=9pt,belowskip=9pt,
  xleftmargin=8pt,xrightmargin=8pt,framesep=6pt,
  rulecolor=\color{black!35},
  commentstyle=\color{black!65}\upshape,
  keywordstyle=\color{black}\bfseries,
  stringstyle=\color{black}\upshape,
  frame=single,framerule=0pt,backgroundcolor=\color{black!3}
}
\lstdefinestyle{jsonstyle}{language={},style=paper-code}
\lstdefinestyle{bashstyle}{language=bash,style=paper-code}
\newcommand{\bench}[1]{#1}
\newcommand{\system}[1]{\textsc{#1}}

\usepackage{amsthm}
\usepackage{mathrsfs}

\newcommand{\Goal}{\mathsf{Goal}}
\newcommand{\Eval}{\mathsf{Eval}}
\newcommand{\Sat}{\mathsf{Sat}}
\theoremstyle{definition}
\newtheorem{modelproposition}{Proposition}[section]
  \newtheorem{modellemma}{Lemma}[section]

\title{\system{VeriPower}: A Spiral Approach\\to Agentic Chip Design and Verification}
\author{Haocheng Ma\\
  Huawei Technologies\\
  \texttt{mahaocheng@huawei.com}
  \And
  Guanyuan Chen\\
  Huawei Technologies\\
  \texttt{chenguanyuan1@hisilicon.com}
  \And
  Yier Jin\\
  Huawei Technologies\\
  \texttt{yier.jin@huawei.com}
}
\hypersetup{
  pdftitle={VeriPower: A Spiral Approach to Agentic Chip Design and Verification},
  pdfauthor={Haocheng Ma, Guanyuan Chen, Yier Jin},
}
\begin{document}
\maketitle
\fancyhead{}

\renewcommand{\refname}{References}
\begin{abstract}
 We introduce \system{VeriPower}, a chip front-end development method for coding agents, implemented as a plugin for general-purpose agent harnesses. Based on a formal model and analysis of chip front-end development, \system{VeriPower} takes a spiral approach in which design and checking evolve together across iterations under shared requirements. Domain-specific skills guide technical work in design, verification, and PPA (power, performance, and area) evaluation. They support design refinement through early checking feedback grounded in the original requirements and guide revisions through diagnosis and change-impact assessment. The workflow engine coordinates affected work through artifact dependencies and maintains the correspondence between checking conclusions and current artifacts, supporting subsequent iterations and completion assessment for the current delivery. 
 We evaluate \system{VeriPower} on three tasks: the Transformer inference core \bench{gateGPT}, the FlashAttention core FSA, and the \bench{Coral-NPU} processor subsystem. The coding agent passes full acceptance on two tasks with \system{VeriPower}, compared with none when running alone. On \bench{Coral-NPU}, neither configuration passes full acceptance, but the agent passes 12 of 19 independent functional checks with \system{VeriPower}, compared with 6 alone. Code is available at \url{https://github.com/chipweaver/veripower}. 
\end{abstract}

\section{Introduction}
\label{sec:intro-expanded-review}

\hypertarget{review-p01}{}
 Coding agents read project files, write and revise code, invoke tools, and adapt their work to execution feedback. A large language model (LLM) performs reasoning and decision-making from task requirements, project contents, and feedback, while an agent harness manages model calls, tool execution, and the context used for reasoning~\citep{barbaste2026harness}. Coding agents are already used in practical software development~\citep{naqvi2026helix,gray2026minions}, and their use is extending to chip front-end design and verification~\citep{cadence2026chipstackrtl}. 

\hypertarget{review-p02}{}
 Completing a chip front-end design requires coordinated design, verification, and evaluation of power, performance, and area (PPA) against shared requirements. Starting from functional requirements and PPA targets, design work refines the specification, architecture, and interfaces and expresses computation, storage, and control in register-transfer-level (RTL) code. Functional verification uses a verification environment and electronic design automation (EDA) tools to simulate the RTL and check its behavior against functional requirements. PPA evaluation synthesizes RTL into a gate-level netlist and analyzes its power, performance, and area. Engineers interpret both kinds of feedback against requirements, determine revisions, coordinate the work those revisions affect, and repeat the necessary verification and evaluation~\citep{keating2002rmm,weste2011cmos}. 

\hypertarget{review-p03}{}
 Research on coding agents for chip development has focused on individual tasks and workflow organization. ChipV-RTL generates RTL from specifications and revises it using results from a given simulation environment~\citep{chipvrtl2026}. Dr.~RTL improves the timing and area of existing RTL through synthesis feedback, preserving behavior through sequential equivalence checking~\citep{drrtl2026}. GoGoTB develops verification environments for existing RTL, refining tests through simulation feedback and coverage gaps~\citep{gogotb2026}. These methods iterate on design or verification tasks separately, without a method for their joint evolution. For workflow organization, LEGO packages existing design and verification methods as composable skills~\citep{lego2026}, while CHIA orchestrates RTL implementation, verification, and synthesis evaluation and uses verification feedback to drive revisions~\citep{chia2026}. These frameworks emphasize task composition and execution, without an overall development method for evolving design, verification, and PPA evaluation together under shared requirements. 

\hypertarget{review-p04}{}
 Coordinating design, verification, and PPA evaluation is difficult because their interdependencies persist across iterations: improving individual tasks independently does not guarantee convergence of the overall design. \textbf{First, design refinement and feedback depend on each other.} Refining specifications and RTL requires verification and PPA feedback, while producing that feedback depends on the emerging specification and RTL. Some design decisions therefore become a shared basis for development before they are fully confirmed. Refining this shared basis necessarily entails cross-task iteration, and delayed feedback can expand rework and slow overall convergence.

\textbf{Second, revision decisions depend on both causes and consequences.} Verification and PPA failures can arise from different causes, including RTL defects, verification-environment errors, and incorrect timing constraints. Addressing them affects overall requirement satisfaction, requires changes to related work, and can alter the applicability of earlier verification results. New defects introduced by a revision and invalidated artifacts can offset local progress, leaving overall requirements unmet despite repeated repairs. 

\hypertarget{review-p06}{}
 Building on a formal model and analysis of chip front-end development, we introduce \system{VeriPower}, a development method for coding agents. \textbf{\system{VeriPower} takes a spiral approach to iterative development, allowing design and checking to evolve together under shared requirements.} We combine top-down requirements refinement with bottom-up feasibility analysis to develop the design, using early checks against the original requirements to guide its refinement. We combine diagnosis with change-impact assessment to plan revisions that address the current problem while accounting for other requirements, and coordinate changes to related artifacts with renewed checks.

We implement \system{VeriPower} as a plugin for general-purpose agent harnesses. Domain-specific skills provide task instructions for technical work in design, verification, and PPA evaluation, while a workflow engine coordinates task execution and successive iterations through artifact dependencies. 

\hypertarget{review-p11}{}
 Our contributions are:
\begin{enumerate}
\item \textbf{A formal model and analysis of chip front-end development.} We develop a unified formal model of artifacts, activity execution, and overall completion criteria, and analyze dependencies in design confirmation, coordinated revision, and the reuse of prior conclusions.
\item \textbf{A coordinated development method for coding agents.} We introduce \system{VeriPower}, which takes a spiral approach to organizing design, verification, and PPA evaluation. Continuing feedback and coordinated revisions allow candidate formation and checking to advance together under shared requirements.
\item \textbf{An execution framework for continued development.} We implement \system{VeriPower} as a plugin for general-purpose agent harnesses. Domain-specific skills guide technical work, while the workflow engine coordinates task execution through artifact dependencies and checks that conclusions correspond to current artifacts. Together, they support iterative development and completion assessment.
\item \textbf{An empirical evaluation of complete delivery.} In end-to-end comparisons on three chip front-end tasks, the coding agent passes full acceptance on two tasks with \system{VeriPower}, compared with none alone. Further experiments and case analyses examine design formation and revision, requirements-driven verification, and workflow coordination.
\end{enumerate} 

 We release \system{VeriPower} and the accompanying benchmarks to support reuse and further research. \footnote{\system{VeriPower}: \url{https://github.com/chipweaver/veripower}. Benchmarks: \url{https://github.com/chipweaver/veripower-bench}.}

\section{Chip Development: Formal Model and Analysis}
\label{sec:frontend-model}

 Chip front-end development is an iterative process in which design, verification, and PPA evaluation evolve under shared requirements. Their interdependencies extend from candidate formation to subsequent revision, requiring design and checking to advance together. This section develops a formal model that relates development artifacts, activity execution, and checking feedback, with task completion defined against the original requirements. The analysis provides a basis for organizing these iterations. 

\subsection{Development Configurations and Completion Criteria}
\label{ssec:model-goal}

 Table~\ref{tab:model-objects} summarizes the main development objects. A development configuration $c$ records the artifacts currently adopted by the project and their contents. Let $\mathcal K$ be the set of object identifiers. Each $k$ identifies a file, structured object, or external resource, and $c(k)$ is its currently adopted content. Objects that have not been produced or are not currently adopted remain unassigned. Revisions can give the same object different contents; historical versions are retained in the project state introduced below. 

\begin{table}[!htbp]
\captionsetup{position=bottom}
\centering
\small
\renewcommand{\arraystretch}{1.22}
\begin{tabularx}{\linewidth}{@{}>{\raggedright\arraybackslash}p{0.23\linewidth}>{\raggedright\arraybackslash}X@{}}
\toprule
\raggedright\arraybackslash \textbf{Object} & \raggedright\arraybackslash \textbf{Role}\\
\midrule
\raggedright\arraybackslash Requirements and specifications & \raggedright\arraybackslash Record requirements, behavior, and design decisions as the basis for implementation and checking.\\
\addlinespace[3pt]
\raggedright\arraybackslash RTL and implementation representations & \raggedright\arraybackslash Describe hardware behavior and structure; synthesis produces netlists for PPA analysis.\\
\addlinespace[3pt]
\raggedright\arraybackslash Verification environments and results & \raggedright\arraybackslash Define stimuli, expected behavior, and checking logic; record execution results for the objects used.\\
\addlinespace[3pt]
\raggedright\arraybackslash PPA analysis materials & \raggedright\arraybackslash Specify libraries, timing constraints, workloads, and analysis scope, with corresponding metrics and reports.\\
\bottomrule
\end{tabularx}
\par\normalsize
\caption{Development objects and their roles in assessing overall completion.}
\label{tab:model-objects}
\end{table}

 The original requirements and their interpretation, denoted by $\mathcal R$, provide a common standard for evaluating artifacts. Working documents, including the specification and requirements ledger, are produced and revised during development and must be checked against $\mathcal R$. Revising these documents does not itself change $\mathcal R$. Functional conditions specify whether RTL behavior meets requirements under the task's interface, operating environment, and input/output timing rules. PPA conditions specify whether power, performance, and area meet their targets under task-approved libraries, constraints, workloads, and analysis scopes. 

 We express artifact completeness, mutual consistency, and requirement satisfaction as technical conditions $\psi$ on configurations. Whether a condition holds is determined by artifact contents and the interpretation specified by the task; checks provide evidence for assessing it. Write $\Eval_\psi(c)\in\{0,1,\bot\}$ for its evaluation: 0 and 1 indicate false and true, while $\bot$ indicates that the condition is undefined because required objects or interpretation conditions are missing. Being undefined differs from being unchecked or unconfirmed. We write $\Sat_\psi(c)$ when the condition is defined and true, that is, $\Eval_\psi(c)=1$. Appendix~\ref{app:model-configuration} defines configurations and conditions precisely, and Appendix~\ref{app:model-behavior} gives their functional and PPA interpretations. 

 The artifact goal requires all necessary artifacts to be present, mutually consistent, and compliant with their requirements: 
\begin{equation}
\label{eq:model-goal}
\Goal_{\mathcal R}(c)=
\Sat_{\mathsf{Complete}_{\mathcal R}}(c)
\land\Sat_{\mathsf{Coherent}_{\mathcal R}}(c)
\land\bigwedge_{r\in\mathcal R_{\mathrm{cfg}}}\Sat_r(c).
\end{equation}
 Here, $\mathsf{Complete}_{\mathcal R}$ states that the required artifacts are included in the current configuration. $\mathsf{Coherent}_{\mathcal R}$ expresses their mutual consistency: specifications must agree with implementation representations, and checking and analysis materials must apply to the implementation being evaluated. The set $\mathcal R_{\mathrm{cfg}}$ contains the requirements evaluable from artifact contents, including functional, PPA, and verification-artifact requirements. This set is fixed by the task and does not shrink when materials are missing. The task also determines the required artifacts, consistency relations, and interpretations of requirements. The artifact goal is false whenever a required condition is false or undefined. 

 The artifact goal specifies what the current artifacts must satisfy. Determining whether prescribed verification actually occurred and used materials corresponding to the current deliverable also requires the execution history. Task completion combines the artifact goal with these process conditions. The next subsection describes artifact evolution and activity execution; Appendix~\ref{app:model-process} gives the full completion criterion. 

\subsection{Development States and Transitions}
\label{ssec:model-activities}

 We refer to technical work such as design, verification, evaluation, and review as \emph{development activities}, and to one execution of an activity as a \emph{run}. A project state $s$ records current artifacts, historical versions, runs, and their reports. Its currently adopted artifacts form the configuration $c_s$. A transition $s\xrightarrow{\ell}_{\mathcal R}s'$ denotes a project operation, with label $\ell$ specifying the operation and its parameters. Creating or revising artifacts produces new versions; adopting artifacts updates the current configuration. Appendix~\ref{app:model-transitions} defines the state and transition rules. 

 A run's results concern the materials it actually read. If artifacts change during execution, a version already read may differ from the one currently adopted. We therefore record the objects, versions, contents, and order of actual reads. For a run of activity $a$, let $\xi$ be its read sequence and $\operatorname{mat}_s(\xi)$ the corresponding material sequence. The execution relation $\mathcal T_a$ relates these materials to possible outputs $O$ and terminal outcomes $z$: 
\begin{equation}
\label{eq:model-activity}
\bigl(\operatorname{mat}_s(\xi),O,z\bigr)\in\mathcal T_a.
\end{equation}
 A run may return a pass, fail, or unknown verdict, an exception, or a blocked outcome. A call that has not returned remains running. Later revisions do not alter the content of completed reads. A result obtained from old inputs therefore does not automatically evaluate new artifacts; its applicability to the current configuration must be reassessed. Appendix~\ref{app:model-material} establishes read preservation. 

 Verdicts and measurements in activity reports constitute development feedback. They describe results obtained from the actual materials under the checking conditions used. A specification, an implementation, and the expected results used by a checker can agree with one another while all deviating from the original requirements. Passing checks thus does not guarantee the artifact goal (Appendix~\ref{app:model-report}). Feedback informs the confirmation and revision of design choices, while $\mathcal R$ remains the standard for evaluating artifacts. 

 A coding agent performs development work within this model. The language model proposes actions using the materials and feedback it has obtained; the harness manages context, interprets actions, and operates on the project through the engineering execution environment. The project state describes actual artifacts and activities, whereas the agent's local state describes the information it has acquired and retained. New reads and tool feedback can change that local state and subsequent actions. Appendix~\ref{app:model-controller} formalizes this execution and proves that its project operations follow the transition rules above. 

\subsection{Analysis of Iterative Development}
\label{ssec:model-analysis}

\paragraph{Candidate Formation and Confirmation.}
 Refining specifications and RTL requires feedback from verification and evaluation, which in turn require executable design and checking materials. Input availability means that an activity has the materials needed to run; technical confirmation means that the relevant design choices have sufficient support. These are distinct: a candidate can be ready for checking while some design choices remain unconfirmed. Requiring confirmation before checking can prevent the very execution needed to produce confirming feedback. 

\begin{modelproposition}[Closed Confirmation Dependencies]
\label{prop:model-confirmation}
 Let $K$ be a set of activities, none of which has started in the initial state. Before starting, each activity requires at least one confirmation record absent from that state and producible only by completing an activity in $K$. If no external producer exists and candidates cannot be executed without these confirmations, no activity in $K$ can be the first to start. 
\end{modelproposition}

\begin{proof}
 Suppose an activity in $K$ were the first to start. Its required confirmation record is absent initially and can only be produced by an activity in $K$ that completed earlier. Some activity in $K$ must therefore have started earlier, a contradiction. 
\end{proof}

 Checking candidates that are ready for execution yields feedback for confirming or revising design choices. Specifications, RTL, and checking work all depend on these choices, so affected artifacts must be revised together. Design refinement and checking consequently require iteration across development activities. 

\paragraph{Local Repair and Overall Completion.}
 Failure feedback must be interpreted against the original requirements and the actual materials. The same fail verdict can arise from an error in design behavior, expected results, or analysis settings, so the verdict alone does not identify what to revise; Appendix~\ref{app:model-report} constructs such cases. Once the cause is identified, a revision must also be assessed for its effects on other requirements and artifact consistency. Resolving a local problem does not guarantee that the overall requirements are met. 

\begin{modelproposition}[Local Repair and Overall Completion]
\label{prop:model-local}
 There exist a chip development task with a satisfiable artifact goal and a revision sequence for that task permitted by the transition rules such that every revision changes its targeted required condition from false to true, yet no configuration in the sequence satisfies the artifact goal. 
\end{modelproposition}

 The proof is in Appendix~\ref{app:model-local-proof}. Local repairs can satisfy different requirements in different iterations, whereas the artifact goal requires all conditions to hold in the same configuration. Revision assessment must therefore consider both the resolution of the current problem and changes to other conditions. 

\paragraph{Revisions and the Validity of Prior Conclusions.}
 A prior conclusion concerns particular artifacts, and a revision can change its applicability to the current design. To capture a technical condition's artifact dependencies, let $B_\psi\subseteq\mathcal K$ identify a set of development objects. We call $B_\psi$ a \emph{sufficient semantic support} for $\psi$ if the presence and contents of these objects suffice to determine its evaluation, requiring 
\begin{equation}
\label{eq:model-support}
\forall c,c',\quad c|_{B_\psi}=c'|_{B_\psi}
\ \Longrightarrow\ \Eval_\psi(c)=\Eval_\psi(c').
\end{equation}
 The set $B_\psi$ identifies the objects to compare, and $c|_{B_\psi}$ extracts their currently adopted contents. Both configurations are restricted to the same identifiers; equality requires the corresponding objects to have the same presence and contents. 

 Because these objects determine the evaluation of $\psi$, changes outside $B_\psi$ preserve that evaluation. A true condition remains true. Conversely, making a false or undefined required condition true requires changing the presence or content of at least one object in $B_\psi$. Changing an object in this set does not necessarily invalidate a previously true condition; whether the conclusion still holds depends on the specific revision. Appendix~\ref{app:model-support-proof} gives the proofs. 

 Artifact dependencies identify potentially affected work, while reusing a conclusion also requires checking how its analysis materials relate to the current design. For example, after an RTL revision, an unchanged netlist used for power analysis must still be shown to correspond to the current RTL. The prior power conclusion continues to hold provided that the netlist is unchanged, it still corresponds to the current RTL, and the rest of the analysis basis is unchanged.

\FloatBarrier
\section{VeriPower}
\label{sec:veripower-method}

 \system{VeriPower} organizes a coding agent's development work through a spiral approach~\citep{boehm1988spiral}, using the overall completion criteria in Section~\ref{sec:frontend-model} as a common standard. Candidate formation and checking advance together through continuing feedback and coordinated revision. Design methods produce candidates that can be checked, verification methods provide early feedback for refinement, and data management links artifacts to checking results so that successive iterations can build on prior work. We implement this approach as a plugin for general-purpose agent harnesses: domain-specific skills guide technical work within tasks, and a workflow engine coordinates execution using artifact dependencies and run records. 

\begin{figure}[!htbp]
  \centering
  \includegraphics[width=\linewidth]{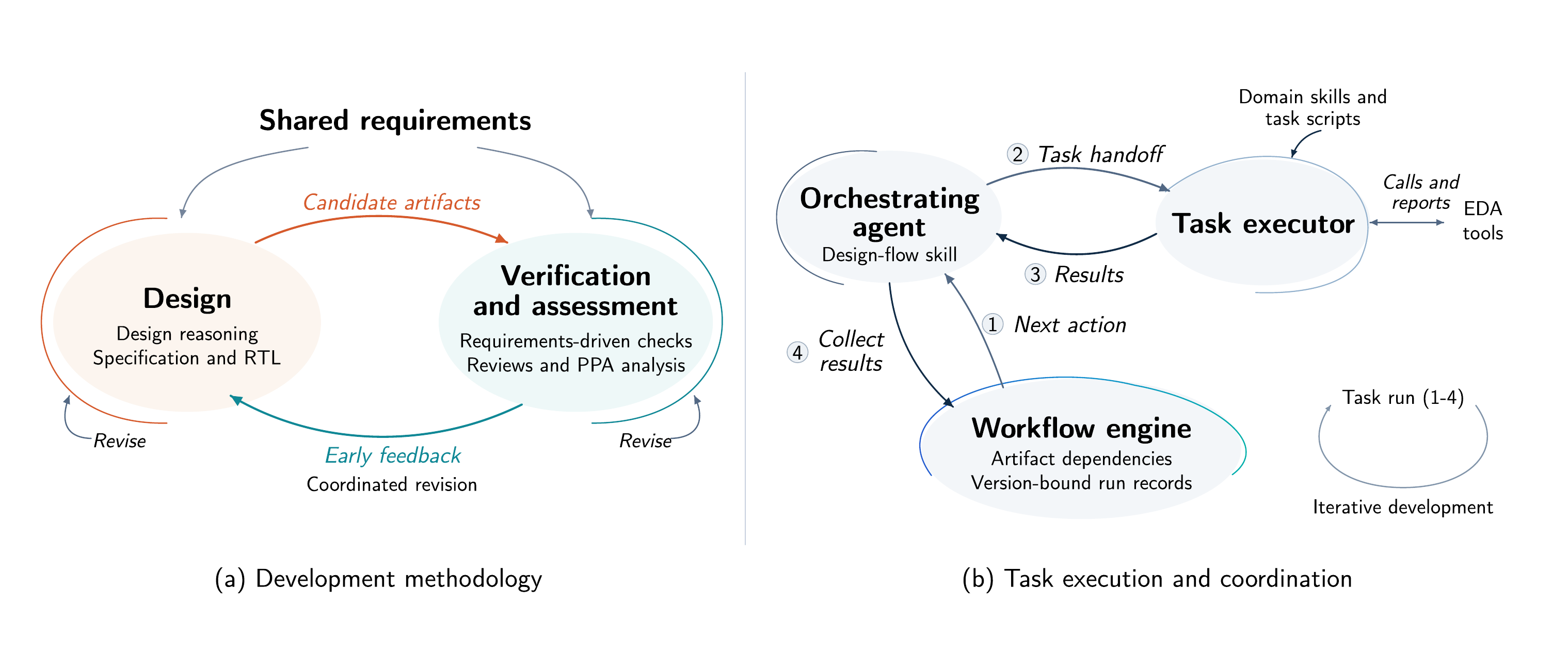}
  \caption{VeriPower's methodology and mechanisms. (a) A spiral approach organizes iterative development around shared requirements. Design methods support candidate formation, verification methods provide early feedback, and local refinement and coordinated revision advance the design. (b) Domain-specific skills and task scripts guide technical tasks. The orchestrating agent and workflow engine organize execution, using artifact dependencies and run records to coordinate revisions and connect iterations.}
  \label{fig:vp-method-overview}
\end{figure}

\subsection{Task-Based Iteration}
\label{ssec:vp-organization}

 \system{VeriPower} organizes iterations around technical tasks and the artifacts they consume and produce. Each task specifies its inputs, objective, domain guidance, deliverables, and checking responsibilities. Dependencies arise from the production and use of artifacts and identify work potentially affected by a change. The coding agent executes tasks using domain-specific skills for design reasoning, implementation, checking, and diagnosis, together with tool results provided by task scripts. The workflow engine uses submitted results and artifact dependencies to coordinate execution and rework. Appendix~\ref{app:vp-task-rules} lists the tasks. 

 Shared requirements connect these tasks. The specification task organizes the original requirements into a ledger, assigning stable identifiers while retaining their original wording, applicability conditions, numerical targets, and assessment responsibilities. Design decisions, testpoints, measurements, and task conclusions refer to requirements through these identifiers. The ledger is checked against the original materials when created or revised; design and checking continue to use the original requirements $\mathcal R$ as their common standard. 

 Task handoff and result submission connect technical work to process coordination (Figure~\ref{fig:vp-method-overview}(b)). An orchestrating agent (the orchestrator) follows the \texttt{design-flow} skill and uses the harness to arrange execution according to task declarations. Handoff materials provide the current inputs, existing artifacts, and reasons for rework. Executors use task scripts to submit verdicts, delivery manifests, and technical evidence. After confirming that an executor has finished, the orchestrator asks the engine to collect the result, publish artifacts, and update run records. The engine combines artifact dependencies with result applicability to arrange subsequent work. Figure~\ref{fig:vp-task-artifact-relations} in the appendix shows the relationships among tasks, artifacts, and task conclusions. 

 Executors improve their own artifacts through local loops. When feedback requires changes to shared design decisions or another task's artifacts, the task responsible for those artifacts performs the revision, coordinated with affected work. These cross-task iterations allow design and checking to evolve together (Figure~\ref{fig:vp-method-overview}(a)), with each iteration's artifacts and verdicts informing the next. The following subsections explain candidate formation and early feedback, diagnosis and coordinated revision, and continuity and completion across iterations. 

\FloatBarrier
\subsection{Candidate Formation and Early Feedback}
\label{ssec:vp-formation-feedback}

 To obtain feedback early enough to guide design refinement, \system{VeriPower} starts verification planning once an initial specification is available and incorporates both early reviews and subsequent tool analyses into iteration. A passing task result concerns only the deliverables and checking scope of that run. Candidate artifacts can therefore proceed to further checking while some design choices remain unconfirmed; subsequent feedback confirms or revises those choices (Section~\ref{ssec:model-analysis}). 

\paragraph{Design Reasoning.}
 The specification and RTL tasks develop the design. Domain-specific skills provide templates for structural reasoning and implementation, and require a separate executor to review deliverables. Executors combine top-down requirements refinement with bottom-up feasibility analysis: functional requirements and PPA targets determine required behavior and timing budgets, while dataflow, storage organization, critical paths, and resource costs inform structural choices. Feasibility analysis in turn tests higher-level decompositions and budgets. Hierarchy, modularity, regularity, and locality guide structural boundaries while accounting for both local implementation and global constraints~\citep{weste2011cmos}. 

 The specification task records this reasoning in a design description, shared boundaries, and constraint materials, providing a common basis for RTL implementation and verification planning. Shared boundaries define external behavior, interfaces, and timing conditions. The design description also records operation ordering, relationships among control signals, and data-retention conditions that internal components must jointly respect. Specification review checks the ledger, design, and checking objectives against the original requirements, identifying contradictory or unsupported decisions. The RTL task uses the structural rationale to choose internal decomposition, preserves these boundaries and constraints in the implementation, and checks behavior and global constraints through compilation and a separate technical review. Appendix~\ref{app:vp-guidance} gives the structural reasoning guidance in the template. 

\paragraph{Requirements-Driven Verification.}
 Requirements-driven verification links original requirements to testpoints, expected behavior, and assessment criteria~\citep{chapman2014rdvt}. The verification-planning skill guides executors in developing a checking strategy from the current specification and revising it as the design evolves. Executors plan stimuli, observation paths, reference models, and checking logic, together with the workloads and measurement semantics of power scenarios. Reference models and expected values are derived from task requirements and independent reference materials; RTL provides a basis for comparison in behavior analysis and diagnosis. 

 Planning review assesses whether the testpoints and proposed methods can check their associated requirements. If specification issues prevent effective checking, the verification-planning task returns the review findings and their technical basis to the specification task for assessment and revision. After the verification environment is implemented, the simulation executor follows the skill to arrange a separate checker review. This review examines whether the stimuli, observations, and checking logic can detect violations and trigger test failure. It covers the full checking chain from the basis of expected behavior to failure reporting; Appendix~\ref{app:vp-guidance} provides the guidance. 

\paragraph{Feedback and Confirmation.}
 Functional simulation reports test execution, behavior checks, and coverage. The simulation task analyzes coverage gaps using uncovered source conditions, stimuli, and checking logic. Coverage-driven verification guides test improvement~\citep{accellera2011uvmguide}, while design defects are assigned to the responsible task for revision, after which the affected regression tests are rerun. 

 PPA feedback combines tool measurements with technical analysis. Synthesis and static timing analysis produce structural, area, and timing results for the implementation and constraints used. Power analysis uses activity data from planned scenarios to compute average power over the measurement interval. Task scripts compare measurements with numerical targets using the prescribed quantities and units; executors check the analysis scope and measurement meaning against requirements before judging whether they are met. Review findings and tool results are associated with requirement identifiers, with the materials and measurement conditions recorded. Executors use this feedback to assess design choices and determine further checking and revision. 

\subsection{Diagnosis and Coordinated Revision}
\label{ssec:vp-revision}

 Technical diagnosis turns reported problems into grounds for revision and identifies the task responsible for the change. Executors analyze causes against the original requirements using implementation behavior and checking materials, conducting targeted experiments when evidence is insufficient. The responsible task then develops a revision and assesses its effects on other requirements and artifact consistency. Revisions are evaluated against the artifact goal defined in Equation~\eqref{eq:model-goal}. 

 When simulation fails and responsibility for the repair is unclear, \system{VeriPower} schedules a dedicated diagnosis task. It examines the implementation, verification environment, results, and necessary waveforms from the failed run, tests causal hypotheses against requirements and reference materials, and records the problem location, technical basis, and responsible task. If the cause remains unresolved, the diagnosis identifies missing evidence for the orchestrator. Other tasks can also report evidence-based assignments in their results. 

 The workflow engine organizes revisions through artifact dependencies. For a failed task $a$, eligible repair tasks are limited to $a$ itself and upstream tasks that directly or indirectly supply its inputs; technical diagnosis determines the specific assignment. The orchestrator can supplement or revise that assignment through further analysis and records the reasons. Unresolved or out-of-range assignments are clarified before rework proceeds. The engine consolidates problems assigned to the same task into one rework run, whose handoff includes the relevant failures, diagnosis, and input changes. 

 Rework uses the domain guidance of the responsible task. Executors revise that task's artifacts against the original requirements, shared design decisions, and applicable constraints, retaining unaffected content. They reassess the revised artifacts using the skill's review and checking requirements. Review findings and tool evidence support the technical verdict. The executor submits this verdict with the deliverables in a new run result. 

 The engine schedules renewed checking from the revised artifacts and run records. Checks depending on a revision wait for upstream rework to finish and are scheduled once inputs are available and upstream tasks have passing results applicable to the current artifacts. The workflow engine prevents tasks with upstream/downstream dependencies from executing concurrently, while independent tasks may run in parallel. Re-executed tasks assess their assigned requirements using updated artifacts and produce new feedback and task conclusions. 

\subsection{Evidence Continuity and Completion}
\label{ssec:vp-continuity}

 Data management links task verdicts to the artifacts used, supporting subsequent iterations and completion assessment for the current delivery. The workflow engine identifies potentially affected tasks from artifact dependencies and checks whether existing records apply to the current artifacts. Executors assess the actual technical impact to determine which evidence can be reused and which checks must be repeated. The engine generates content fingerprints, for example by hashing, to check whether materials used across runs are the same. At dispatch it records declared input fingerprints; when collecting a result, it validates the result structure, publishes the artifacts in the delivery manifest, and records their output fingerprints. Each run record thus associates a verdict with its inputs and deliverables, allowing the engine to check whether a prior passing record still applies to the current artifacts. 

 Let $r$ be the latest collected result record for a task, $q_r$ its verdict, and $I_r$ and $O_r$ the sets of path--fingerprint pairs for declared inputs and published outputs. Let $h_s(p)$ be the current fingerprint of path $p$ in project state $s$, or $\bot$ if unavailable. Applicability is checked by 
\begin{equation}
\label{eq:vp-current}
\operatorname{Current}(r,s)\iff
q_r=\mathsf{pass}\ \land\
\forall(p,v)\in I_r\cup O_r:\,
h_s(p)\neq\bot\ \land\ h_s(p)=v.
\end{equation}
 This criterion checks declared and recorded file dependencies. A record ceases to apply when its inputs or published artifacts no longer match; matching passing records remain usable. A newly collected failed or blocked result supersedes an earlier passing result. Version checks link run records to current artifacts, providing an operational basis for assessing the continued applicability of prior conclusions in Section~\ref{ssec:model-analysis}. The technical meaning of a conclusion remains determined by the checking method and its analysis scope. 

 A rework task receives change information, relevant failures and diagnosis, and existing source files, analysis settings, and reusable materials. Based on the implementation, analysis conditions, and measurement scope, its executor chooses whether to regenerate an implementation, add checks, or reassess existing measurements, and produces a new conclusion for the current deliverables. 

 From run records and current files, the engine identifies unfinished tasks, tasks requiring rework, and tasks with inapplicable results, while retaining results that still apply. The same artifacts and records support work across iterations and sessions. The orchestrator can identify runs whose results remain uncollected and continue pending work. 

 Overall completion assessment checks requirement verdicts and their technical basis, and whether those verdicts and evidence correspond to the current delivery. Responsible tasks report requirement satisfaction with measurement sources or review evidence; numerical assessments use the quantities, units, and scenarios prescribed by the task. Before ending development, the orchestrator confirms that every run has ended and its result has been collected. The engine requires the latest passing records of mandatory tasks to apply to current artifacts and checks that their latest records cover every delivered file. The orchestrator then consolidates verdicts and technical evidence against the original requirements. When the task requires an acceptance record, the orchestrator makes the decision within its authorization and binds that decision to the artifacts and results at that time.

\FloatBarrier
\section{Evaluation}
\label{sec:vp-evaluation}
\definecolor{vpEvalTint}{HTML}{EDF3F9}
\begingroup
\raggedbottom

 We first evaluate \system{VeriPower}'s overall development outcomes through end-to-end comparisons (Section~\ref{ssec:vp-eval-delivery}). We then examine design formation and revision (Section~\ref{ssec:vp-eval-decisions}), requirements-driven verification (Section~\ref{ssec:vp-eval-candidates}), and workflow coordination (Section~\ref{ssec:vp-eval-continuity}). 

\paragraph{Experimental Setup.}
 We use three chip development tasks. \bench{gateGPT}~\citep{gategpt2024} requires a single-layer Transformer inference core with incremental decoding; FSA~\citep{fsa2025} requires a FlashAttention core operating on a single tile; and \bench{Coral-NPU}~\citep{coralnpu2025} requires a RISC-V scalar and floating-point subsystem with an Advanced eXtensible Interface (AXI).

The end-to-end experiments compare a coding agent running alone (the control configuration) with the agent using the \system{VeriPower} plugin. All three tasks use Claude Code. For each task, both configurations use the same main model and task instructions, each undertaking one independent development run. Both are evaluated using the same independent functional tests and acceptance criteria. Functional tests assess implementation behavior; full acceptance additionally checks the prescribed verification activities, coverage, and PPA requirements. Appendix~\ref{ssec:vp-eval-archived} gives the acceptance criteria. Sections~\ref{ssec:vp-eval-decisions}--\ref{ssec:vp-eval-continuity} present separate comparisons and case analyses of specific methods, with their settings described in the corresponding sections. 

\subsection{End-to-End Development}
\label{ssec:vp-eval-delivery}

 The \system{VeriPower} configuration passes full acceptance on two of the three tasks, compared with none for the control (Table~\ref{tab:vp-eval-delivery}). Both configurations pass independent RTL functional tests on \bench{gateGPT} and FSA. However, the control fails to meet the Universal Verification Methodology (UVM) and coverage requirements on \bench{gateGPT}, and the clock-domain crossing (CDC) analysis requirements on FSA. 

\begin{table}[!htbp]
  \captionsetup{position=bottom}
  \centering
  \small
  \renewcommand{\arraystretch}{1.25}
  \setlength{\tabcolsep}{5pt}
  \begin{tabular*}{\linewidth}{@{}ll@{\extracolsep{\fill}}cc@{\hspace{18pt}}cc@{}}
    \toprule
    \multirow{2}{*}{\textbf{Task}} & \multirow{2}{*}{\textbf{Main model}} & \multicolumn{2}{c}{\textbf{Independent functional tests}} & \multicolumn{2}{c}{\textbf{Full acceptance}} \\
    \cmidrule(lr){3-4}\cmidrule(lr){5-6}
     & & Coding agent & + VeriPower & Coding agent & + VeriPower \\
    \midrule
    \bench{gateGPT} & GLM-5.2 & $\checkmark$ & $\checkmark$ & $\times$ & $\checkmark$ \\
    FSA & GLM-5.2 & $\checkmark$ & $\checkmark$ & $\times$ & $\checkmark$ \\
    \bench{Coral-NPU} & Opus-5 & 6/19 & \textbf{12/19} & $\times$ & $\times$ \\
    \bottomrule
  \end{tabular*}
  \par\normalsize
  \caption{The \system{VeriPower} configuration passes full acceptance on \bench{gateGPT} and FSA, and passes more independent functional checks on \bench{Coral-NPU} than the control. $\checkmark$/$\times$ denote pass/fail. Full acceptance assesses functionality and prescribed engineering requirements together (Appendix~\ref{ssec:vp-eval-archived}).}
  \label{tab:vp-eval-delivery}
\end{table}

 The control's \bench{gateGPT} UVM test ends at simulation time zero, without driving transactions or comparing results; condition, finite-state machine (FSM), and toggle coverage fall below the required thresholds. The verification environment delivered with \system{VeriPower} completes a UVM regression with line, condition, FSM, and toggle coverage all above 90\%. On FSA, the control's CDC constraints omit reset-port settings, leaving the resulting two Errors unresolved. The \system{VeriPower} constraints include these settings and produce a CDC report with zero Errors. 

 On \bench{Coral-NPU}, the \system{VeriPower} configuration passes 12/19 independent functional checks, compared with 6/19 for the control; neither passes full acceptance. The four checks for basic reads/writes, read/write stress, backpressure, and draining transactions before halt all pass with \system{VeriPower} and fail in the control.

For example, after external reset release, the control asserts write-address READY before internal reset has been released. An address handshaken externally is therefore not received by the internal logic. Its self-written test waits a fixed interval before sending a transaction, bypassing this window. The \system{VeriPower} implementation permits READY only after internal reset release, avoiding address loss under this condition. 

\FloatBarrier
\subsection{Design Formation and Revision}
\label{ssec:vp-eval-decisions}

 \system{VeriPower}'s domain guidance supports design formation and implementation revision so that design choices account for functional and PPA requirements. Through microarchitecture comparisons and revision cases, we examine how requirements refinement and feasibility analysis inform design trade-offs, and how diagnosis and change-impact analysis guide repairs (Sections~\ref{ssec:vp-formation-feedback} and~\ref{ssec:vp-revision}). 

\paragraph{Design Formation.}
 We compare microarchitecture design in two groups under the same requirements, external interfaces, and clock constraints. The specification-defined group follows a microarchitecture prescribed in the specification. The implementer-selected group determines the microarchitecture through requirements refinement and feasibility analysis. Both groups estimate resource use and execution cycles. 

\begin{figure}[!htbp]
  \centering
  \includegraphics[width=\linewidth]{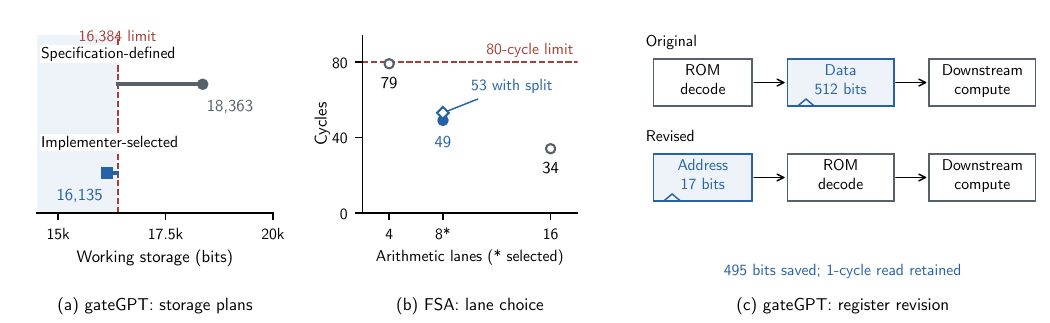}
  \caption{ Constraint-driven design choices and implementation revision. (a) Working-storage estimates for the specification-defined and implementer-selected \bench{gateGPT} plans; shading marks the region within the limit. (b) Estimated FSA cycles for different lane counts. The filled point and asterisk mark the selected configuration; the diamond shows the estimate after further splitting exponentiation. Dashed lines in (a) and (b) indicate the respective limits. (c) Read-only memory (ROM) read-register revision in a separate \bench{gateGPT} implementation case. Each capacity is the combined total for both ROMs; read latency remains one cycle. }
  \label{fig:vp-eval-design-formation}
\end{figure}

 The \bench{gateGPT} task limits working storage to 16,384~bits\footnote{Working storage includes the key--value (KV) cache and all registers, but excludes constant ROM contents.} and requires outputs to match the supplied fixed-point reference. For each layer of the multilayer perceptron (MLP), the reference accumulates products before applying shifts and saturation. The specification-defined design executes one layer at a time, storing the entire 1,440-bit first-layer output vector. Its total working storage is 18,363~bits, exceeding the limit. 

 Requirements refinement in the implementer-selected group establishes two conditions for rescheduling: preserve the quantization steps and prevent accumulator overflow. Feasibility analysis shows that, under these conditions, each first-layer result can update the weighted sums for all second-layer outputs as it is produced, preserving the fixed-point outputs. This streaming schedule retains only one 16-bit intermediate result. With other storage reuse, the plan uses 16,135~bits in total, within the limit (Figure~\ref{fig:vp-eval-design-formation}(a)). 

 FSA requires arithmetic resources to be shared across computation steps, with latency at most 80 cycles per output tile under continuously valid inputs and no output backpressure. The implementer-selected group refines these requirements into the ordering of matrix multiplication, exponentiation, reciprocal computation, and other operations, scheduling them on shared parallel arithmetic lanes. Each lane contains one multiplier and one adder; feasibility analysis determines the lane count. 

 Cycle accounting estimates 79 cycles for four lanes, leaving only one cycle of headroom for later timing adjustments. Eight lanes require an estimated 49 cycles, or 53 if exponentiation is split across multiple cycles to meet timing. Some steps in exponentiation and reciprocal computation must execute serially, limiting the benefit of further parallelism: sixteen lanes double the arithmetic resources but save only 15 cycles over eight lanes. The eight-lane design is therefore selected to balance resource use with headroom for later revisions (Figure~\ref{fig:vp-eval-design-formation}(b)). 

\paragraph{Design Revision.}

 FSA exceeds its output-error bound on a valid input. The simulation task finds that increasing reciprocal precision while retaining the exponentials and weighted sums brings the error within the bound. The RTL implementation task accordingly adds one reciprocal-correction iteration using an existing arithmetic unit. The revision resolves the error violation and remains within the latency limit despite adding three cycles. Because it introduces new control states, an independent review calls for reset tests in those states and renewed functional and timing checks. The revised implementation passes these checks (Appendix~\ref{ssec:vp-eval-revision-details}). 

 In a separate \bench{gateGPT} implementation case, an independent review identifies 425~bits of excess working storage and proposes replacing two ROM read-data registers with address registers. This moves ROM decoding into the same clock cycle as downstream computation, so the review calls for the affected timing path to be rechecked. The RTL implementation task makes this change, saving 495~bits and bringing working storage within the limit while retaining one-cycle read latency and the existing schedule. Subsequent simulation confirms unchanged outputs and cycle counts, and timing analysis confirms compliance with the original clock requirement (Figure~\ref{fig:vp-eval-design-formation}(c)). 

\FloatBarrier
\subsection{Requirements-Driven Verification}
\label{ssec:vp-eval-candidates}

 \system{VeriPower}'s requirements-driven verification organizes checks around the original requirements to provide feedback for design and revision (Section~\ref{ssec:vp-formation-feedback}). We compare two verification approaches on \bench{gateGPT} and FSA, examining how requirements are carried into checks and how those checks affect delivery and rework. The control organizes verification from the functional description and design provided by the specification task. The requirements-driven group derives testpoints, expected behavior, and assessment criteria from the original requirements and uses the requirements ledger to assign checking responsibilities. 

 On \bench{gateGPT}, the control's specification omits RTL-language requirements, coverage thresholds, and lint/CDC requirements. Subsequent simulation, synthesis, and lint use SystemVerilog mode and do not check conformance to the required Verilog-2001 standard. Although the delivered RTL passes independent functional tests, it uses SystemVerilog-specific syntax prohibited by the task. Verification in the requirements-driven group covers all original requirements, retaining the prescribed language standard, coverage thresholds, and lint/CDC requirements. 

 The original FSA task assesses numerical correctness through final-output error. The control adds error bounds on intermediate results, causing verification-environment rework and blocking power evaluation. To check these values, the environment reads internal RTL arrays directly. Synthesis changes their representation, causing compilation to fail in the gate-level simulation needed for power evaluation. The simulation task then adjusts signal access separately for RTL and the netlist, allowing power evaluation to continue. The requirements-driven group checks final-output error against the original criteria and avoids this rework. Appendix~\ref{ssec:vp-eval-verification-details} gives examples of the checks. 

\subsection{Workflow Coordination}
\label{ssec:vp-eval-continuity}

 \system{VeriPower}'s workflow engine uses artifact dependencies to coordinate revision and renewed checking across tasks and checks whether task results apply to the current delivery (Sections~\ref{ssec:vp-revision} and~\ref{ssec:vp-continuity}). We compare agent-managed coordination with engine coordination, first assessing judgments after artifact changes and then comparing delivery outcomes, model input, and elapsed time during continued development. 

\paragraph{Dependency and Completion Judgments.}
 On FSA, we compare the two coordination methods on three types of judgment: which task results remain applicable and which tasks must run after artifact changes; which tasks still need to run during continuous rework; and whether development can end and which task must address any unmet conditions. Both methods use the same model and harness and receive the same design and verification files, run records, and file-change information. With agent-managed coordination, the agent reads and analyzes these materials to answer. With engine coordination, the engine checks result applicability, identifies pending tasks, and evaluates completion conditions. A response counts as correctly completed only if it returns within the time limit and all required judgments are correct. 

 After artifact changes, engine coordination correctly completes 33/33 judgments, compared with 24/33 for agent-managed coordination, which makes six errors and returns no valid judgment in three cases. Engine coordination is correct at all five continuous-rework checkpoints, versus three for agent-managed coordination. Of the 21 completion judgments, engine coordination correctly completes 18 and agent-managed coordination 16 (Figure~\ref{fig:vp-eval-engine-judgments}). 

\begin{figure}[!htbp]
  \centering
  \includegraphics[width=\linewidth]{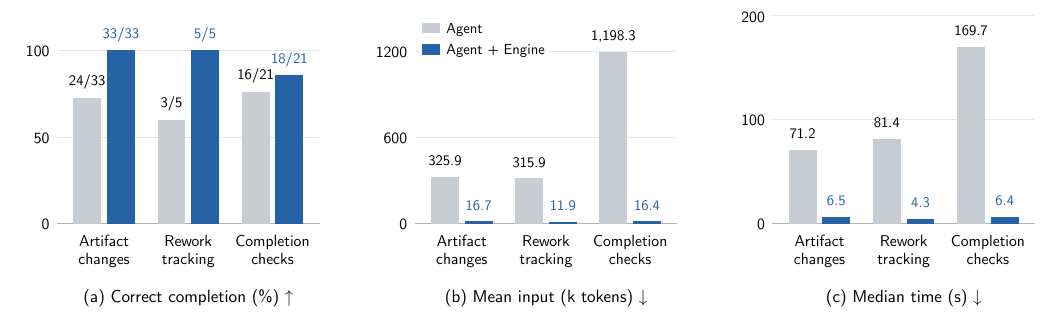}
  \caption{ Relative to agent-managed coordination, engine coordination achieves higher correct completion, lower mean model input per judgment, and shorter median judgment time. In all panels, gray bars denote agent-managed coordination (Agent) and blue bars denote engine coordination (Agent + Engine). (a) Correct completion requires timely return and correctness of all fields. Labels show completed/total judgments, with continuous rework counted by checkpoint. (b) Mean model input per judgment in thousands of tokens, including cache reads. (c) Median judgment time in seconds, including program computation and the agent's answer. }
  \label{fig:vp-eval-engine-judgments}
\end{figure}

 For example, after a verification-environment change, the agent treats the prior power-analysis result as applicable and fails to identify the need to repeat power analysis. The engine identifies that the result concerns the earlier environment and marks power analysis as pending. These checks of task results and subsequent tasks reduce the agent's need to read and compare files individually. Across the three judgment types, engine coordination reduces mean model input per judgment by 94.9\%--98.6\% relative to agent-managed coordination and also reduces median judgment time. Figure~\ref{fig:vp-eval-engine-judgments}(b--c) reports model input and judgment time; Appendix~\ref{ssec:vp-eval-judgment-details} gives the judgment conditions and correctness results. 

\paragraph{Continued Development.}
 We consider two continued-development scenarios on FSA: repairing the output-error violation in Section~\ref{ssec:vp-eval-decisions}, and increasing the target frequency from 100 to 125~MHz while retaining the other requirements. 

\begin{table}[!htbp]
  \captionsetup{position=bottom}
  \centering
  \small
  \renewcommand{\arraystretch}{1.25}
  \setlength{\tabcolsep}{8pt}
  \begin{threeparttable}
  \begin{tabular*}{\linewidth}{@{}ll@{\extracolsep{\fill}}crr@{}}
    \toprule
    \textbf{Scenario} & \textbf{Coordination} & \textbf{Full acceptance} & {\makecell{\textbf{Input} $\downarrow$\\(M tokens)}} & {\makecell{\textbf{Time} $\downarrow$\\(min)}} \\
    \midrule
     Numerical repair  & Agent & 2/2 & 30.94 & \textbf{26.9} \\

             & Agent + Engine & 2/2 & \textbf{28.04} & 44.1 \\
    \addlinespace[7pt]
     Frequency update  & Agent & 2/2 & 39.28 & \textbf{33.9} \\

                 & Agent + Engine & 2/2 & \textbf{27.70} & 44.2 \\
    \bottomrule
  \end{tabular*}
  \vspace{3pt}
  \begin{tablenotes}[flushleft]
    \small
    \item[]  Note: Each scenario comprises two paired comparisons. Input and elapsed time are means. Input includes the main session and all subsessions, including cache reads; elapsed time covers the full development run. Bold values indicate the lower input or elapsed time within a scenario. 
  \end{tablenotes}
  \end{threeparttable}
  \par\normalsize
  \caption{ Both coordination methods pass full acceptance. Engine coordination uses fewer input tokens, while agent-managed coordination takes less elapsed time. }
  \label{tab:vp-eval-development}
\end{table}

 Each pair uses the same model, harness, and computing resources. The two runs start from the same implementation, verification environment, and task results and share domain-specific skills and tools. Agents devise revisions in both configurations; subsequent tasks are arranged either by the agent itself or by the engine using artifact dependencies. The numerical repair changes RTL and repeats affected functional verification and PPA evaluation. The frequency update keeps RTL unchanged, resynthesizes to meet the 8~ns timing requirement, and reevaluates power for the new netlist and operating clock. 

 Engine coordination uses fewer input tokens in all four pairs. Mean input falls by approximately 9.4\% for numerical repair and 29.5\% for the frequency update, while mean development time increases in both scenarios (Table~\ref{tab:vp-eval-development}). Appendix~\ref{ssec:vp-eval-development-details} describes the experimental settings and acceptance methods. 

\FloatBarrier
\endgroup

\section{Related Work}
\label{sec:related-review}

\subsection{Agent-Based Chip Design and Verification}

 Agent-based chip development spans RTL generation, implementation optimization, and verification-environment construction. ChipV-RTL decomposes RTL generation for intellectual-property (IP) blocks using information locality in the specification, retrieves relevant materials for each subtask, and revises code through simulation feedback~\citep{chipvrtl2026}. Dr.~RTL optimizes the timing of existing RTL through critical-path analysis, parallel candidate exploration, and synthesis feedback. It preserves functional behavior through sequential equivalence checking and captures optimization experience as reusable skills~\citep{drrtl2026}. 

 For verification automation, UVM$^{2}$ extracts functional points from specifications, generates UVM environments, and refines environments and stimuli using simulation errors and coverage~\citep{uvmmachine2025}. LLM4Cov uses execution-validated data and staged training to learn policies that generate and revise testbenches in response to simulation feedback~\citep{llm4cov2026}. GoGoTB relates coverage targets to specified behavior, addresses coverage gaps according to their causes, and combines domain knowledge with hierarchical execution control to develop verification environments~\citep{gogotb2026}. These methods verify a given design and use feedback to refine verification environments and tests. \system{VeriPower} integrates verification with ongoing design development, using shared requirements to guide design reasoning and early checks, and coordinating the resulting revisions to design and checking. 

 CHIA expresses and executes hardware/software co-design workflows as cyclic graphs involving agents and tools, with both programs and agents deciding subsequent work~\citep{chia2026}. Its RTL-extension and critical-path optimization cases incorporate functional checks and implementation metrics into feedback. \system{VeriPower} provides a domain method for complete chip front-end development. Its tasks incorporate candidate formation, diagnosis, and change-impact analysis; its workflow engine coordinates affected work through artifact dependencies and maintains the association between judgments and the artifacts used. 

\subsection{Coding Agent Harnesses and Development Methods}

 Codex, Claude Code, OpenCode, and DeepSeek Harness support development through tool execution, context management, and extension interfaces~\citep{codexharness2026,claudecode2025,opencodeplugins2026,deepseekharness2026}. Skills and plugins allow professional guidance and execution control to be added to these platforms, providing a reusable runtime foundation for domain methods. In engineering practice, OpenAI's harness engineering stores project knowledge in versioned repository materials and enforces architectural constraints through static checks and structural tests~\citep{lopopolo2026harnessengineering}. 

 Among reusable development methods, Superpowers develops implementation plans through substantial upfront design, then organizes implementation and revision through test-driven development, review, and root-cause diagnosis, reflecting a fast-waterfall approach~\citep{superpowers2026,vincent2026dorodango}. Spec Kit structures development around specifications, technical plans, and tasks, checks their consistency, and assesses requirement satisfaction after implementation, adding unfinished work as subsequent tasks~\citep{speckit2026}. Recuris uses task progress to guide skill calls, diagnoses skill-use problems from execution records, and updates skill content, invocation policies, and state-update rules after validation~\citep{yu2026recuris}. \system{VeriPower} likewise provides professional guidance through skills, using early feedback to support design reasoning and assessing revisions for their effects on requirement satisfaction and artifact consistency. 

 For development across iterations, Harness-of-Harness organizes planning, implementation, and independent testing on an existing harness, carrying plans, issue records, and checking evidence into subsequent iterations to support continued software improvement~\citep{yan2026hoh}. Our work starts from the dependencies among chip artifacts and checking activities, combining professional methods with the coordination of feedback-driven revisions to design and checking. 

\subsection{Iterative Development and Dependency Management}

 Iteration and professional methods play complementary roles. Boehm's spiral model organizes development cycles around objectives, alternatives, and risks, linking evaluation to the choice of subsequent work~\citep{boehm1988spiral}. Requirements-driven verification connects requirements to verification objectives, checks, and results, providing evidence for requirement satisfaction~\citep{chapman2014rdvt}. We analyze candidate confirmation, coordinated revision, and conclusion applicability through the interdependencies of chip artifacts and activities (Section~\ref{sec:frontend-model}), and incorporate iterative organization and professional methods into agent tasks. 

 Artifact updates and conclusion reuse also involve dependency management studied in incremental builds. Build Systems \`a la Carte separates dependency-respecting scheduling from the decision to rebuild an existing result, providing a common account of multiple build systems~\citep{buildsystems2018}. \system{VeriPower} combines artifact-dependency management with technical judgment in chip development. The workflow engine coordinates affected tasks and checks that judgments correspond to current artifacts. Domain executors analyze the technical impact of changes to determine which checks must be repeated and whether existing measurements can be reused.

\section{Conclusion}
\label{sec:vp-conclusion}

 We presented \system{VeriPower}, a chip front-end development method for coding agents, implemented as a plugin for general-purpose agent harnesses. Based on a formal analysis of dependencies among development activities, \system{VeriPower} takes a spiral approach to organizing design, verification, and PPA evaluation, allowing candidate formation, checking feedback, and coordinated revisions to advance under shared requirements. 

 In the end-to-end comparisons, \system{VeriPower} passes full acceptance on tasks where the control does not. Further comparisons and case analyses show that professional guidance improves design decisions and requirement checks, while dependency-based coordination reduces omissions of related work after artifact changes.

\FloatBarrier
\section*{LLM Usage Disclosure}

We used large language models to assist with drafting and revising the manuscript. The authors reviewed and edited the resulting text and take full responsibility for the final content.

\bibliographystyle{colm2026_conference}
\bibliography{refs}

@misc{gategpt2024,
  author       = {Guzman, Fabio},
  title        = {{gateGPT}: a Hardware Implementation of {microGPT}},
  year         = {2026},
  url          = {https://github.com/fguzman82/gateGPT},
}

@misc{fsa2025,
  author       = {{VCA-EPFL}},
  title        = {{FSA}: Fusing {FlashAttention} within a Single Systolic Array},
  year         = {2025},
  url          = {https://github.com/VCA-EPFL/FSA},
}

@misc{coralnpu2025,
  author       = {{Google Research}},
  title        = {{Coral NPU}: an Open-Source Machine Learning Accelerator Core},
  year         = {2025},
  url          = {https://github.com/google-coral/coralnpu},
}

@article{drrtl2026,
  author        = {Fang, Wenji and Lu, Yao and Liu, Shang and Wang, Jing and
                   Guo, Ziyan and He, Junxian and Tu, Fengbin and Xie, Zhiyao},
  title         = {{Dr.~RTL}: Autonomous Agentic {RTL} Optimization through
                   Tool-Grounded Self-Improvement},
  journal       = {arXiv preprint arXiv:2604.14989},
  year          = {2026},
  url           = {https://arxiv.org/abs/2604.14989},
}

@inproceedings{chipvrtl2026,
  author        = {Lyu, Hanqi and Huang, Di and Zhu, Yaoyu and Liu, Kangcheng and
                   Dou, Bohan and Li, Chongxiao and Jin, Pengwei and Cheng, Shuyao and
                   Zhang, Rui and Du, Zidong and Guo, Qi and Hu, Xing and Chen, Yunji},
  title         = {{QiMeng-ChipV-RTL}: Exploiting Information Locality for
                   {IP}-level {Verilog} Generation},
  booktitle     = {Proceedings of the 43rd International Conference on
                   Machine Learning (ICML)},
  year          = {2026},
  url           = {https://arxiv.org/abs/2602.00704},
}

@inproceedings{llm4cov2026,
  author        = {Zhang, Hejia and Yu, Zhongming and Ho, Chia-Tung and
                   Ren, Haoxing and Khailany, Brucek and Zhao, Jishen},
  title         = {{LLM4Cov}: Execution-Aware Agentic Learning for
                   High-coverage Testbench Generation},
  booktitle     = {Proceedings of the 43rd International Conference on
                   Machine Learning (ICML)},
  year          = {2026},
  url           = {https://arxiv.org/abs/2602.16953},
}

@inproceedings{lego2026,
  author        = {Lou, Jincheng and Xu, Ruohan and Ma, Jiecheng and
                   Tao, Runzhe and Qu, Xinyu and Lin, Yibo},
  title         = {{LEGO}: An {LLM} Skill-Based Front-End Design
                   Generation Platform},
  booktitle     = {2026 International Symposium of EDA (ISEDA)},
  year          = {2026},
  url           = {https://yibolin.com/publications/papers/RTL_ISEDA2026_Lou.pdf},
}

@inproceedings{uvmmachine2025,
  author        = {Ye, Junhao and Hu, Yuchen and Xu, Ke and Pan, Dingrong and
                   Chen, Qichun and Zhou, Jie and Zhao, Shuai and Fang, Xinwei and
                   Wang, Xi and Guan, Nan and Jiang, Zhe},
  title         = {From Concept to Practice: An Automated {LLM}-aided
                   {UVM} Machine for {RTL} Verification},
  booktitle     = {2025 IEEE/ACM International Conference on Computer
                   Aided Design (ICCAD)},
  pages         = {1--9},
  year          = {2025},
  doi           = {10.1109/ICCAD66269.2025.11240679},
}

@article{buildsystems2018,
  author        = {Mokhov, Andrey and Mitchell, Neil and Peyton Jones, Simon},
  title         = {Build Systems {\`a} la Carte},
  journal       = {Proceedings of the ACM on Programming Languages},
  volume        = {2},
  number        = {ICFP},
  pages         = {79:1--79:29},
  year          = {2018},
  doi           = {10.1145/3236774},
}

@misc{claudecode2025,
  author        = {{Anthropic}},
  title         = {How {Claude Code} Works},
  year          = {n.d.},
  url           = {https://code.claude.com/docs/en/how-claude-code-works},
  note          = {Official documentation. Accessed October 14, 2026},
}

@book{weste2011cmos,
  author        = {Weste, Neil H. E. and Harris, David Money},
  title         = {{CMOS VLSI} Design: A Circuits and Systems Perspective},
  edition       = {4th},
  publisher     = {Addison-Wesley},
  year          = {2011},
  url           = {https://pages.hmc.edu/harris/cmosvlsi/4e/cmosvlsidesign_4e_ch1.pdf},
}

@book{keating2002rmm,
  author        = {Keating, Michael and Bricaud, Pierre},
  title         = {Reuse Methodology Manual for System-on-a-Chip Designs},
  edition       = {3rd},
  publisher     = {Springer},
  year          = {2002},
  doi           = {10.1007/b116360},
}

@inproceedings{chapman2014rdvt,
  author        = {Chapman, Serrie-Justine and Galpin, Darren and Bartley, Mike},
  title         = {Requirements Driven Verification Methodology
                   (for Standards Compliance)},
  booktitle     = {Design and Verification Conference and Exhibition Europe
                   (DVCon Europe)},
  year          = {2014},
  url           = {https://dvcon-proceedings.org/wp-content/uploads/requirements-driven-verification-methodology-for-standards-compliance.pdf},
}

@manual{accellera2011uvmguide,
  author        = {{Accellera}},
  title         = {Universal Verification Methodology ({UVM}) 1.1 User's Guide},
  year          = {2011},
  month         = may,
  url           = {https://www.accellera.org/images/downloads/standards/uvm/uvm_users_guide_1.1.pdf},
}

@article{barbaste2026harness,
  author        = {Barbaste, Paul and Darrigol, Tristan and Vu, Germain
                   and Wiltberger, Tom},
  title         = {Harness Engineering: Anatomy, Architecture, and Evolution
                   of Coding Agents---A Source-Code Study of Eleven Systems},
  journal       = {arXiv preprint arXiv:2609.00006},
  year          = {2026},
  url           = {https://arxiv.org/abs/2609.00006v1},
}

@misc{naqvi2026helix,
  author        = {Naqvi, Talha},
  title         = {{Helix}: The Internal Tool Powering Our {Shopify} App's
                   Native Migration},
  year          = {2026},
  month         = sep,
  howpublished  = {Shopify Engineering},
  url           = {https://shopify.engineering/helix},
}

@misc{cadence2026chipstackrtl,
  author        = {{Cadence Design Systems}},
  title         = {Cadence Expands {ChipStack} {AI} Super Agent with a New
                   Agent for {RTL} Generation and Early {PPA} Optimization},
  year          = {2026},
  month         = sep,
  howpublished  = {Cadence Newsroom},
  url           = {https://login.cadence.com/content/cadence-www/global/en_US/home/company/newsroom/press-releases/pr/2026/cadence-expands-chipstack-ai-super-agent-with-a-new-agent-for.html},
}

@article{gogotb2026,
  author        = {Xin, Xin and Lou, Jincheng and Li, Junhui and Yan, Jinglin
                   and Xiao, Panda and Wu, Di and Li, Haixiao and Lu, Weicong
                   and Fan, Weijian and Qu, Xinyu and Zhao, Yuxiang and Yu, Min
                   and Di, Zhixiong and Lin, Yibo},
  title         = {{GoGoTB}: Agentic {RTL} Verification with
                   Specification-Grounded Coverage Closure},
  journal       = {arXiv preprint arXiv:2607.26181},
  year          = {2026},
  url           = {https://arxiv.org/abs/2607.26181v1},
}

@article{chia2026,
  author        = {Cui, Angela and Hermida-Rivera, Ferran and Toubes, Jack
                   and Gupta, Raghav and Fang, Jim and Zhang, Chengyi Lux
                   and Schwarz, Ella and Kim, Junha and Shao, Yakun Sophia
                   and Nikolic, Borivoje and Fletcher, Christopher W.
                   and Karandikar, Sagar},
  title         = {{CHIA}: An Open-Source Framework for Principled, Agentic
                   {AI}-Driven Hardware/Software Co-Design Research},
  journal       = {arXiv preprint arXiv:2606.27350},
  year          = {2026},
  url           = {https://arxiv.org/abs/2606.27350v3},
}

@misc{gray2026minions,
  author        = {Gray, Alistair},
  title         = {Minions: {Stripe}'s One-Shot, End-to-End Coding Agents---Part 2},
  year          = {2026},
  month         = feb,
  howpublished  = {Stripe Dot Dev Blog},
  url           = {https://stripe.dev/blog/minions-stripes-one-shot-end-to-end-coding-agents-part-2},
}

@misc{lopopolo2026harnessengineering,
  author        = {Lopopolo, Ryan},
  title         = {Harness Engineering: Leveraging {Codex} in an Agent-First World},
  year          = {2026},
  month         = feb,
  howpublished  = {OpenAI Engineering},
  url           = {https://openai.com/index/harness-engineering/},
}

@article{lee1998tagged,
  author  = {Lee, Edward A. and Sangiovanni-Vincentelli, Alberto},
  title   = {A Framework for Comparing Models of Computation},
  journal = {IEEE Transactions on Computer-Aided Design of Integrated Circuits and Systems},
  volume  = {17},
  number  = {12},
  pages   = {1217--1229},
  year    = {1998},
  url     = {https://ptolemy.berkeley.edu/publications/papers/98/framework/ieeeVersion.pdf},
}

@article{halpern1990knowledge,
  author  = {Halpern, Joseph Y. and Moses, Yoram},
  title   = {Knowledge and Common Knowledge in a Distributed Environment},
  journal = {Journal of the ACM},
  volume  = {37},
  number  = {3},
  pages   = {549--587},
  year    = {1990},
  url     = {https://groups.csail.mit.edu/tds/papers/Halpern/JACM90.pdf},
}

@article{boehm1988spiral,
  author        = {Boehm, Barry W.},
  title         = {A Spiral Model of Software Development and Enhancement},
  journal       = {Computer},
  volume        = {21},
  number        = {5},
  pages         = {61--72},
  year          = {1988},
  doi           = {10.1109/2.59},
}

@misc{superpowers2026,
  author        = {Vincent, Jesse},
  title         = {Superpowers},
  year          = {2026},
  url           = {https://github.com/obra/superpowers/tree/bb92a77741419a4ab5f06e711a283343f1ada0c3},
  note          = {Version 7.0.0, revision bb92a77; accessed 2026-10-14},
}

@misc{vincent2026dorodango,
  author        = {Vincent, Jesse},
  title         = {Dorodango},
  year          = {2026},
  month         = feb,
  url           = {https://blog.fsck.com/2026/02/10/dorodango/},
}

@misc{speckit2026,
  author        = {{GitHub}},
  title         = {Spec Kit},
  year          = {2026},
  url           = {https://github.com/github/spec-kit/tree/96774bc52fd7dccc7185791e1cac7572b9e09dea},
  note          = {Revision 96774bc; accessed 2026-10-14},
}

@misc{codexharness2026,
  author        = {{OpenAI}},
  title         = {{Codex CLI}},
  year          = {2026},
  url           = {https://github.com/openai/codex/tree/4906ddf5b80d4cf4e54ac1a22dc000c389835e9c},
  note          = {Revision 4906ddf; accessed 2026-10-14},
}

@misc{opencodeplugins2026,
  author        = {{Anomaly}},
  title         = {{OpenCode} 2: Plugins},
  year          = {n.d.},
  url           = {https://opencode.ai/v2/docs/plugins},
  note          = {Official documentation. Accessed October 14, 2026},
}

@misc{deepseekharness2026,
  author        = {{DeepSeek-AI}},
  title         = {{DeepSeek Harness}: Everything Is a Plugin},
  year          = {2026},
  url           = {https://github.com/deepseek-ai/deepseek-harness/tree/d743267388641bc76f17c45ce8b4c231aed1d32c},
  note          = {Revision d743267; accessed 2026-10-14},
}

@article{yan2026hoh,
  author        = {Yan, Haoyang and Su, Min-Le and Zhang, Hangfan and
                   Li, Zhanhao and Zhang, Chen and Zhang, Shao and Chen, Yang and
                   Bai, Lei and Hu, Shuyue},
  title         = {Harness-of-Harness: Multi-Day Autonomous Software
                   Development with Continual Improvement},
  journal       = {arXiv preprint arXiv:2609.01481},
  year          = {2026},
  url           = {https://arxiv.org/abs/2609.01481v1},
}

@article{yu2026recuris,
  author        = {Yu, Zhaochen and Wu, Yingcheng and Yin, Zhenfei and
                   Chen, Kaiyuan and Zhao, Zhe and Wang, Mengdi and Yan, Shuicheng
                   and Yang, Ling},
  title         = {Recursive Experiential-Working Memory Evolution
                   for Long-Horizon Agent Harnesses},
  journal       = {arXiv preprint arXiv:2608.24876},
  year          = {2026},
  url           = {https://arxiv.org/abs/2608.24876v1},
}
\clearpage
\appendix
\raggedbottom
\section{Model Semantics and Proofs}
\label{app:frontend-model}

 This appendix defines the development objects, evaluation conditions, and activity execution used in Section~\ref{sec:frontend-model}, and proves the properties underlying its analysis. A task instance fixes the objects and their content types, original requirements and their interpretation, initial materials, activity execution relations, and completion requirements. A configuration records currently adopted contents; the project state additionally records versions and actual activity executions. The artifact goal is evaluated on a configuration, while requirements concerning actual execution are evaluated on a development trace. 

\subsection{Configurations and Technical Conditions}
\label{app:model-configuration}

 Development objects are files, structured objects, and external resources used or produced in a task. Let $\mathcal K$ be their identifier set and $\mathcal V_k$ the permitted contents of object $k$. Identifiers remain fixed across revisions, while versions distinguish successive contents. A development configuration $c$ assigns contents to finitely many currently adopted objects: $c(k)\in\mathcal V_k$ for every $k\in\mathsf{dom}(c)$. Objects not yet produced or not currently adopted are outside its domain. Thus, $c$ is a finite, type-respecting partial assignment on $\mathcal K$; let $\mathcal C$ be the set of such configurations. 

 For $B\subseteq\mathcal K$, the restriction $c|_B$ retains the current contents of objects identified by $B$, with domain $B\cap\mathsf{dom}(c)$. Equality $c|_B=c'|_B$ therefore means that these objects have the same presence and current contents in both configurations. We use this restriction to compare artifacts before and after revision. 

 The original requirements and their interpretation, $\mathcal R$, are fixed within a task instance. Working specifications and requirements ledgers are objects developed from them and remain subject to checking against $\mathcal R$. The instance also specifies the required artifacts, their consistency relations, and functional, PPA, and verification-artifact requirements. We express these requirements on current artifacts as technical conditions $\psi$. 

 Evaluating a technical condition requires the relevant objects and their interpretation. The configurations providing these prerequisites form its interpretation domain $\mathcal D_\psi\subseteq\mathcal C$. The condition $\psi:\mathcal D_\psi\to\{0,1\}$ is false or true within this domain and undefined, denoted by $\bot$, outside it. Define 
\begin{equation}
\label{eq:model-eval}
\Eval_\psi(c)=
\begin{cases}
\psi(c),&c\in\mathcal D_\psi,\\
\bot,&c\notin\mathcal D_\psi,
\end{cases}
\qquad
\Sat_\psi(c)\iff\Eval_\psi(c)=1.
\end{equation}
 The Boolean predicate $\Sat_\psi$ means that the condition is defined and true. Hence, Equation~\eqref{eq:model-goal} has a definite value even on an incomplete configuration: the artifact goal is false if any required condition is undefined or false. The task instance specifies the required artifacts, consistency relations, and each condition's interpretation domain and meaning. 

 This evaluation describes whether artifacts meet requirements; actual checks give executors the evidence for making that judgment. The value $\bot$ indicates missing objects or conditions needed for interpretation, rather than a check not yet performed, insufficient evidence, or an unknown outcome. A condition can have a truth value before the executor can confirm it. A pass verdict must likewise be interpreted using the materials and checking semantics involved. 

\subsection{Functional and PPA Semantics}
\label{app:model-behavior}

 Functional conditions evaluate RTL behavior in the environment prescribed by the task. Let $x$ comprise an RTL implementation and the compilation materials, parameters, and interface configuration needed to interpret it. Interface rules specify observable input/output events, their ordering, and any time tags needed to express response order and deadlines. Let $\mathscr T$ be the space of complete interaction behaviors under these rules, and $\mathscr B_x\subseteq\mathscr T$ the complete behaviors that implementation $x$ can produce. 

 Complete behaviors include infinite execution, indefinite waiting, and maximal finite behaviors ending in termination or an exception. Arbitrarily truncated test prefixes are not complete behaviors. Waiting, termination, and exceptions are thus retained as behaviors to be evaluated. 

 The hardware environment supplies inputs to the RTL and may adapt them to observed outputs. An input strategy $e$ depending on the interaction history describes this behavior. For a finite history $h$, let $\mathcal I(h)$ contain the well-typed next input, wait, and stop actions. The environment's allowed choices satisfy 
\begin{equation}
\label{eq:app-causal-environment}
e(h)\subseteq\mathcal I(h),\qquad e(h)\neq\varnothing.
\end{equation}
 A strategy controls only environment inputs and is defined on histories containing arbitrary well-typed outputs. Types determine the admissible form of events; behavioral properties determine whether outputs meet functional requirements. The history $h_n$ contains the initially visible observations and $n$ completed input/output interactions, with $|h_n|=n$ counting interaction records. Interface rules relate these records to clock cycles or physical time and refine them when simultaneous events must be ordered. 

 Let $\mathscr B_e$ contain the complete behaviors consistent with strategy $e$: each actual input satisfies $i_n\in e(h_n)$, environment termination follows a chosen stop action, and hardware termination or error remains part of the actual behavior. The intersection $\mathscr B_x\cap\mathscr B_e$ describes the behaviors jointly produced by the implementation and environment. The task specifies a nonempty environment family $\mathcal E_{\mathcal R}$ and a behavioral property $\phi_{\mathcal R}$. On configurations where interface and behavioral interpretations exist, define the functional condition by 
\begin{equation}
\label{eq:app-functional}
\begin{aligned}
\mathsf{Fun}_{\mathcal R}(x)\iff{}&\mathsf{WellDefined}_{\mathcal R}(x)\\
&{}\land\forall e\in\mathcal E_{\mathcal R}:\,
\mathscr B_x\cap\mathscr B_e\neq\varnothing\\
&{}\land\forall e\in\mathcal E_{\mathcal R}\,
\forall\tau\in\mathscr B_x\cap\mathscr B_e:\,
\phi_{\mathcal R}(\tau).
\end{aligned}
\end{equation}
 The predicate $\mathsf{WellDefined}_{\mathcal R}$ states that the implementation and interface meet the task's behavioral interpretation conditions. The remaining conjuncts require every allowed environment to admit at least one complete behavior with the implementation, and every such behavior to satisfy $\phi_{\mathcal R}$. Nonemptiness excludes vacuous satisfaction by an empty behavior set. The property $\phi_{\mathcal R}$ expresses the required responses, ordering, and deadlines. If missing interface or behavioral materials prevent interpretation, the condition is undefined under Equation~\eqref{eq:model-eval}. 

 When the task permits a choice of external interface, task-approved rules specify an adaptation relation and environment family for each interface. The original requirements determine the scope of $\mathcal E_{\mathcal R}$ and $\phi_{\mathcal R}$; this scope does not shrink to the inputs that passed a particular check. Behavior sets and their composition draw on the Tagged Signal Model~\citep{lee1998tagged}, with environments, input strategies, and requirements interpreted for the chip development task. 

 For any valid prefix $h$ and continuing input $i\in e(h)$, the environment admits every next output observation of the appropriate type. The strategy restricts only inputs and remains defined on histories extended by arbitrary well-typed outputs. It therefore does not exclude a behavior merely because the output violates a functional requirement. Actual outputs are determined by $\mathscr B_x$, while subsequent inputs may adapt to them. 

 PPA metrics concern a specific implementation and analysis setup. Let $\zeta$ denote the task-approved libraries, constraints, workloads, measurement intervals, and analysis scope, collectively an \emph{analysis protocol}. The task fixes this protocol or permits choices within an allowed range; $\mathsf{Scope}_{\mathcal R}(\zeta)$ means it conforms to the task. A power condition, for example, requires both an applicable protocol and a metric within the bound: 
\[
\mathsf{Scope}_{\mathcal R}(\zeta)\land P_\zeta(c)\leq P_{\max}.
\]
 This expression is evaluated where the protocol and metric are defined. Here $P_{\max}$ is the task's upper bound and $P_\zeta$ its power metric under the protocol. Missing materials or interpretation conditions are handled by the undefined branch of $\Eval$. Values under different protocols concern their respective analysis objects and conditions. 

\subsection{Project State and Transition Rules}
\label{app:model-transitions}

 A configuration records currently adopted contents. Describing how activities produce and use those contents additionally requires versions and actual runs. Project state $s$ comprises artifact versions, activity runs, and declarations, all describing the same project. Version, run, conclusion-declaration, and completion-declaration identifiers belong to disjoint sets. 

 Artifact versions are recorded by $A_s$, $C_s$, and $P_s$. The entry $A_s(v)=(k,b)$ states that version $v$ belongs to object $k$ and contains $b\in\mathcal V_k$; recorded version contents are immutable. The entry $C_s(k)=v$ selects its current version, which must exist in $A_s$ and belong to $k$. The current configuration is therefore 
\[
\mathsf{dom}(c_s)=\mathsf{dom}(C_s),\qquad
c_s(k)=b\quad\text{when }A_s(C_s(k))=(k,b).
\]
 The set $P_s\subseteq\mathsf{dom}(A_s)$ records versions currently available for reading. The map $A_s$ preserves the historical fact that a version was produced, whereas $P_s$ records its present availability. A historical version need not remain readable. 

 Each activity execution has a distinct run identifier $n$. Its record $N_s(n)$ contains the invoked activity $a_n$, actual read sequence, status, and output versions. The activity $a_n$ specifies the program or technical work and its invocation parameters, with execution relation $\mathcal T_{a_n}$. A read entry $(k,v,\mu)$ records the object, version, and mode, where $\mu\in\{\mathsf{current},\mathsf{historical}\}$ selects the version current at the time of reading or a specified historical version. A valid sequence $\xi=((k_i,v_i,\mu_i))_{i=1}^t$ denotes the actual materials 
\begin{equation}
\label{eq:app-materials}
\operatorname{mat}_s(\xi)=((k_i,v_i,b_i,\mu_i))_{i=1}^t,
\qquad A_s(v_i)=(k_i,b_i).
\end{equation}
 The material sequence associates version identifiers with actual contents. The execution relation takes these materials in their read order as input. Outputs $O$ form a finite assignment of contents to objects, respecting their content types. Terminal outcomes in $Z_{\mathrm{term}}$ include verdicts, exceptions, and blocked returns; a call that has not returned remains running. 

 Declarations are recorded by $E_s$ and $J_s$. The former stores conclusions from activity runs about specified artifacts and scopes; the latter stores completion declarations bound to delivery configurations. Both record judgments actually made. Whether those judgments meet task requirements is evaluated through the condition semantics. 

 The initial state satisfies these typing and reference conditions and contains task-provided materials and their availability. It may include existing IP and historical results. Initial and subsequent reports are evaluated under the same semantics. State components not mentioned by an operation below remain unchanged. New versions receive distinct, previously unused identifiers. 

\paragraph{Writing and Withdrawal.}
 A write $W$ assigns new, well-typed contents to finitely many objects. Choose a fresh version $\nu_k$ for each object written and update the history and current selections: 
\begin{equation}
\label{eq:app-write}
\begin{aligned}
A_{s'}&=A_s\cup\{\nu_k\mapsto(k,W(k))\mid k\in\mathsf{dom}(W)\},\\
C_{s'}&=C_s[k\mapsto\nu_k\mid k\in\mathsf{dom}(W)].
\end{aligned}
\end{equation}
 To withdraw the current contents of objects $D\subseteq\mathsf{dom}(C_s)$, set 
$C_{s'}=C_s|_{\mathcal K\setminus D}$.
 Writes create or revise artifacts; withdrawal removes their current adoption, while historical versions remain recorded. The original requirements $\mathcal R$ are fixed within the task instance. A goal change confirmed by the task owner defines a new instance. 

 A material change also specifies the resulting available-version set $P_{s'}\subseteq\mathsf{dom}(A_{s'})$. Deleting physical materials may make versions unreadable, while retained historical materials can remain available for diagnosis. An availability-only change updates $P_s$ alone. 

\paragraph{Reading.}
 A read $\mathsf{Read}(k,v,\mu)$ requires $A_s(v)=(k,b)$ and $v\in P_s$; current-mode reads additionally require $C_s(k)=v$. It returns $b$ without changing the project state. Unavailable materials yield an error or a blocked observation. A read within an activity also requires that run to be running and appends the entry to its read sequence. 

\paragraph{Starting and Finishing Activities.}
 An activity starts according to 
\begin{equation}
\label{eq:app-begin}
\begin{aligned}
\mathsf{Begin}(a,I):\quad&n\notin\mathsf{dom}(N_s),\quad
I\subseteq\mathsf{dom}(C_s),\\
&\mathsf{MaterialsReady}_a(s,I),\\
&N_{s'}=N_s[n\mapsto(a,\epsilon,\mathsf{running},\varnothing)].
\end{aligned}
\end{equation}
 The set $I$ contains the objects needed to start, $\epsilon$ is the empty read sequence, and $\mathsf{MaterialsReady}_a$ expresses material availability and resource prerequisites. Versions actually used are recorded when read. The execution policy specifies technical confirmation requirements separately, distinguishing available execution materials from sufficient grounds for confirmation. 

 An in-run read updates the record as follows: 
\begin{equation}
\label{eq:app-read-run}
\begin{aligned}
\mathsf{ReadRun}(n,k,v,\mu):\quad&N_s(n).\mathsf{status}=\mathsf{running},\\
&A_s(v)=(k,b),\quad v\in P_s,\\
&\mu=\mathsf{current}\Rightarrow C_s(k)=v,\\
&N_{s'}(n).\mathsf{reads}=N_s(n).\mathsf{reads}\cdot(k,v,\mu).
\end{aligned}
\end{equation}
 Concurrent revisions may cause different reads to obtain versions from different times. The execution relation interprets these inputs through their actual material sequence. 

 A run finishes according to 
\begin{equation}
\label{eq:app-finish}
\begin{aligned}
\mathsf{Finish}(n,O,z):\quad&N_s(n).\mathsf{status}=\mathsf{running},\\
&\bigl(\operatorname{mat}_s(\mathsf{reads}_n),O,z\bigr)
\in\mathcal T_{a_n},\quad z\in Z_{\mathrm{term}},\\
&N_{s'}(n).\mathsf{status}=z,\\
&N_{s'}(n).\mathsf{outputs}
=\{k\mapsto\nu_k\mid k\in\mathsf{dom}(O)\}.
\end{aligned}
\end{equation}
 Finishing archives $O$ as fresh versions in $A_{s'}$ without changing current selections. Once the activity has ended, $\mathsf{Publish}(n,D)$ selects outputs to adopt, where $D\subseteq\mathsf{dom}(N_s(n).\mathsf{outputs})$. Publication updates 
\[
C_{s'}=C_s[k\mapsto N_s(n).\mathsf{outputs}(k)\mid k\in D].
\]
 Publication may also adopt outputs from failed activities or from old inputs. Their consistency with current artifacts is evaluated by Equation~\eqref{eq:model-goal}. 

\paragraph{Conclusion and Completion Declarations.}
 A conclusion declaration records an activity's judgment as $E_{s'}(e)=(n,B,\sigma,q)$. Here $e$ is fresh, $n\in\mathsf{dom}(N_s)$ identifies the referenced run, $B$ is a set of existing versions cited as its basis, $\sigma$ is the assessed scope, and $q$ is the verdict. The declaration's $B$ contains concrete material versions, whereas $B_\psi$ in Equation~\eqref{eq:model-support} identifies objects determining a condition's evaluation. Whether the materials support $q$ must be checked against actual reads and activity semantics. 

 A completion declaration selects a delivery and its evaluation point by adding $J_{s'}(d)=(c_s,F)$, with a fresh identifier $d$ and accepted conclusion references $F\subseteq\mathsf{dom}(E_s)$. It binds the current snapshot as $c_d=c_s$. The declaration records the delivery selected at that point; it does not change $\mathcal R$ or any technical condition's truth value. 

 A finite or infinite sequence of transitions following these rules is a \emph{development trace}. It records the project's overall evolution, with individual activity executions distinguished by run identifiers. Indefinite waiting and unfinished revisions remain part of this trace. 

\subsection{Version and Read Preservation}
\label{app:model-material}

\begin{modellemma}[Structural Preservation]
\label{lem:model-structure}
 From an initial state with well-typed objects, unique current selections, and immutable version contents, every transition preserves these structural and reference conditions. 
\end{modellemma}
\begin{proof}
 Writes and activity completion add only fresh versions with well-typed contents, leaving existing versions unchanged. Writes and publication select versions belonging to the corresponding objects; withdrawal restricts the selection domain; other operations preserve current selections. Reads reference only existing, available versions of the specified objects, and conclusion and completion declarations reference existing records. Material changes preserve $P_{s'}\subseteq\mathsf{dom}(A_{s'})$. Each operation preserves these conditions, so induction on transition length establishes them for every trace prefix. 
\end{proof}

\begin{modellemma}[Read Preservation]
\label{lem:model-material-fixed}
 For any sequence $\xi$ of successful reads that has already occurred, its material interpretation is unchanged by subsequent transitions in the trace. 
\end{modellemma}
\begin{proof}
 Every read entry references an existing version. By Lemma~\ref{lem:model-structure}, subsequent operations do not overwrite its contents. Equation~\eqref{eq:app-materials} retrieves these fixed contents entry by entry, so $\operatorname{mat}_s(\xi)$ is preserved. Changing current selections or availability affects only subsequent reads, not the contents used by completed reads. 
\end{proof}

\subsection{Agent Execution and Domain Transitions}
\label{app:model-controller}

 The project state records actual artifacts and activities. The agent's local control state $\eta$ records the information it has actually acquired and retained, together with its execution position. The global execution state is $(s,\eta)$. Initially, $\eta$ comes from the task materials, instructions, and control configuration actually provided; further materials enter through reads and tool observations. Fix a harness control configuration $H$ and a model and invocation configuration $\theta$. The harness constructs context $\kappa$ from local state, and the model produces a proposal $u$: 
\begin{equation}
\label{eq:model-context}
(\kappa,\eta_1)\in\mathsf{Context}_H(\eta),
\qquad u\in\mathsf{Propose}_\theta(\kappa).
\end{equation}
 Here $\eta_1$ is the local state after context construction. Context construction, model proposals, and internal computation use local information and preserve project state. The proposal is stored in the control state and interpreted by the harness as project-operation requests. Actual observations from reads and tool execution update the local state, allowing newly acquired information to affect subsequent operations. 

 The controller selects $r$ from $\mathsf{Request}_H(\eta)$, and the engineering execution environment returns observation $o$ through domain operations. Their composition follows 
\begin{equation}
\label{eq:app-controller-step}
\frac{r\in\mathsf{Request}_H(\eta)\quad
s\xrightarrow{r/o}_{\mathcal R}s'\quad
\eta'\in\mathsf{Update}_H(\eta,r,o)}
{(s,\eta)\xrightarrow{r/o}(s',\eta')}.
\end{equation}
 The relation $\mathsf{Update}_H$ describes how actual observations enter local state and permits information loss or misinterpretation. External activities can change the project independently; the local state updates only upon receiving relevant observations. Actual project changes and changes in the agent's information can therefore occur at different times. 

 Under a fixed control configuration, context and request relations depend only on $\eta$. Two global situations with the same local state thus admit the same sets of contexts and requests. This does not require the executions to select the same element. Different observations can produce different local states and subsequent actions through Equation~\eqref{eq:app-controller-step}. 

 If the small-step execution following interpretation of proposal $u$ returns in finitely many steps, its execution fragment satisfies 
\begin{equation}
\label{eq:model-execution}
(\alpha,s',\eta',o)\in\mathsf{Execute}_H(s,\eta_1,u),
\qquad s\xrightarrow{\alpha}_{\mathcal R}s'.
\end{equation}
 The sequence $\alpha$ retains domain-operation labels in occurrence order, including external and asynchronous operations; $o$ is the returned observation and $\eta'$ the updated local state. Execution may read new materials and branch on them, so the same proposal can lead to different actual revisions. Indefinite waiting remains part of the full composed trace and is not a finitely returning fragment. 

\begin{modellemma}[Domain Projection]
\label{lem:model-projection}
 Removing internal computation steps from a composed trace and retaining project operations in occurrence order yields a valid domain trace or a finite prefix of one. 
\end{modellemma}
\begin{proof}
 Internal steps preserve project state. Request steps use valid domain transitions by Equation~\eqref{eq:app-controller-step}, as do independent external steps. Induction on the number of domain steps establishes the validity of every projected prefix. Infinite domain traces are interpreted by these prefixes in label order. If an infinite internal computation contains only finitely many domain operations, its projection is just that finite prefix. Task completion is still determined by declarations and Equation~\eqref{eq:model-success}. 
\end{proof}

 The distinction between local state and actual execution draws on Halpern and Moses~\citep{halpern1990knowledge}. The controller and model select concrete revisions using information actually obtained. 

\subsection{Process Requirements and Completion}
\label{app:model-process}

 The current configuration describes deliverables; the execution trace also records how they were produced, which activities occurred, and when materials were available. Requirements such as actual execution of specified verification and availability of deliverables at completion depend on this history. Let $\mathcal Q_{\mathcal R}$ be the process conditions specified by the task, $\rho$ a valid finite development trace ending in completion declaration $d$, and $c_d$ its bound configuration snapshot. Task completion requires both the artifact goal and process conditions: 
\begin{equation}
\label{eq:model-success}
\mathsf{Success}_{\mathcal R}(\rho,d)=
\Goal_{\mathcal R}(c_d)
\land\bigwedge_{\chi\in\mathcal Q_{\mathcal R}}\Sat_\chi(\rho,d).
\end{equation}
 Process conditions take $(\rho,d)$ as their argument. Their evaluations $\Eval_\chi(\rho,d)$ and predicates $\Sat_\chi(\rho,d)$ follow Equation~\eqref{eq:model-eval}, with interpretation domains fixed by the task. With no process requirements, the empty conjunction is true. The trace $\rho$ establishes whether activities occurred and were bound to the delivered artifacts; report contents are evaluated on configuration $c_d$. 

\begin{modelproposition}[Distinguishing Actual Execution]
\label{prop:model-process}
 In a model that permits reports to be written directly, there exist process conditions requiring actual verification whose truth cannot be determined solely by the current artifact configuration. 
\end{modelproposition}
\begin{proof}
 Construct two valid traces for the same task, implementation, and verification materials. One starts verification, reads the specified materials, finishes, and produces a report. The other directly writes identical report and log files. Their final configurations are identical, but the required verification occurred only in the first. The process condition therefore has different values on these traces, whereas any predicate of configuration alone must have the same value, a contradiction. 
\end{proof}

 For example, a task may require a specified simulation to have completed using materials corresponding to the delivered RTL. The trace $\rho$ can establish the relevant $\mathsf{Begin}$, reads, and $\mathsf{Finish}$, along with activity identity and material bindings. Preservation of a technical condition establishes equal evaluations across configurations. Meeting process requirements additionally depends on activity--deliverable bindings, occurrence order, and task-specific rules. 

\subsection{Feedback and Original Requirements}
\label{app:model-report}

 A report verdict describes the outcome of a check, while the appropriate revision depends on the cause. Suppose the original functional requirement is to output 1, and a checker compares implementation output with an expected value. Both an implementation output of 0 with an expectation of 1 and an implementation output of 1 with an expectation of 0 produce fail verdicts. The former calls for revising the implementation, the latter the expectation. Thus, a failure must be interpreted against the original requirements and materials used. 

 A specification, implementation, and checker expectation can agree while all deviating from the original requirements. The following construction shows that passing reports tied to current artifacts do not suffice to establish the artifact goal. 

\begin{modelproposition}[Passing Reports and the Artifact Goal]
\label{prop:model-report}
 There exist a task and trace satisfying the structural and execution rules above in which every selected report passes and corresponds to current objects, yet the artifact goal is false. 
\end{modelproposition}
\begin{proof}
 The original requirement is a constant output of 1. The specification activity instead describes a constant output of 0; the RTL activity implements it; and verification uses 0 as the expectation. Simulation correctly compares actual 0 with expected 0 and passes. Synthesis produces the corresponding netlist, other requirements are set to satisfied, and review returns pass. Each activity uses the relevant materials, reports reference current versions, and the specification, RTL, and expectation are internally consistent. Nevertheless, the implementation violates the original output-1 requirement, so Equation~\eqref{eq:model-goal} is false. The control policy constructs these materials using only information actually provided, respecting execution locality. 
\end{proof}

\subsection{Proofs for Iteration Analysis}
\label{app:model-analysis-proofs}

\subsubsection{Local Repair and Overall Completion}
\label{app:model-local-proof}

\begin{proof}[Proof of Proposition~\ref{prop:model-local}]
 Consider three permitted implementations $x_a,x_b,x_c$ with the following functional and area interpretations: 
\[
\begin{array}{c|ccc}
\text{Implementation}&x_a&x_b&x_c\\ \hline
\text{Functional requirement}&0&1&1\\
\text{Area}&1&2&1
\end{array}
\qquad
\mathcal R=\{\text{Functional requirement},\ \text{Area}\leq1\}.
\]
 Set the remaining completeness and consistency conditions to true. A configuration adopting $x_c$ satisfies the artifact goal. Permitted design activities can produce all three implementations and receive accurate feedback. Revising $x_a$ to $x_b$ repairs functionality but exceeds the area bound; revising $x_b$ to $x_a$ repairs area but violates functionality again. Alternating yields $x_a,x_b,x_a,x_b,\ldots$: each revision repairs its targeted problem, yet no configuration satisfies the artifact goal. Each iteration creates fresh versions, reruns checks, and records results according to the rules, giving a valid development trace. The normalized areas provide the feasibility witness required by the construction. 
\end{proof}

\subsubsection{Semantic Support and Condition Preservation}
\label{app:model-support-proof}

 A sufficient semantic support identifies objects whose presence and contents suffice to determine a condition's evaluation. Suppose $B_\psi$ satisfies Equation~\eqref{eq:model-support}. If $c|_{B_\psi}=c'|_{B_\psi}$, the definition gives $\Eval_\psi(c)=\Eval_\psi(c')$ directly. Thus $\Eval_\psi(c)=1$ implies $\Eval_\psi(c')=1$. This preservation also covers undefined evaluations. 

 If a required condition is false or undefined, changing only objects outside its sufficient support cannot restore it and hence cannot achieve the overall goal: 

\begin{modelproposition}[Restoring a Required Condition]
\label{prop:model-restoration}
 Let $\psi$ be a required technical condition of the artifact goal and $B_\psi$ a sufficient support. If $\Eval_\psi(c_b)\neq1$, every configuration $c_f$ satisfying the artifact goal must satisfy 
\begin{equation}
\label{eq:model-necessary-change}
c_f|_{B_\psi}\neq c_b|_{B_\psi}.
\end{equation}
\end{modelproposition}
\begin{proof}
 Suppose $c_f$ and $c_b$ have equal restrictions to $B_\psi$. Equation~\eqref{eq:model-support} gives 
 $\Eval_\psi(c_f)=\Eval_\psi(c_b)\neq1$, contradicting the artifact goal's requirement that $\Eval_\psi(c_f)=1$. 
\end{proof}

 A condition has a semantic dependency on an object if two configurations differing only in that object's presence or content can have different $\Eval$ values. This existential definition means that a change can affect the condition, not that every change invalidates it. For example, $\beta\leq\delta$ depends on $\delta$: with $\beta=1$, changing $\delta$ from 1 to 0 makes the condition false, while changing it to 2 preserves it. Unchanged sufficient support directly guarantees preservation; when support changes, a separate argument about the specific revision can still establish that the condition holds.

\FloatBarrier
\section{VeriPower Tasks and Domain Guidance}
\label{app:vp-execution}

 This appendix details the relationships among the technical tasks introduced in Section~\ref{sec:veripower-method}, their artifacts, and their verdicts, and gives examples of the guidance used for design reasoning and verification checks. 

\subsection{Tasks and Artifact Relations}
\label{app:vp-task-rules}
\label{app:vp-contracts}

 Table~\ref{tab:vp-tasks} lists the main inputs and deliverables of the technical tasks. The eight tasks from specification through power analysis provide the pass/fail verdicts needed for development completion; failure diagnosis provides causes and repair assignments. The original requirement materials are a shared input to these eight tasks. 

\begin{table}[!htb]
\captionsetup{position=bottom}
\centering
\small
\renewcommand{\arraystretch}{1.22}
\def\vpTaskWidth{0.19}\def\vpInputWidth{0.33}
\begin{tabularx}{\linewidth}{@{}>{\raggedright\arraybackslash}p{\vpTaskWidth\linewidth}>{\raggedright\arraybackslash}p{\vpInputWidth\linewidth}>{\raggedright\arraybackslash}X@{}}
\toprule
\raggedright\arraybackslash \textbf{Task} & \raggedright\arraybackslash \textbf{Main inputs} & \raggedright\arraybackslash \textbf{Work and deliverables}\\
\midrule
\raggedright\arraybackslash Specification & \raggedright\arraybackslash Original requirements and reference materials & \raggedright\arraybackslash Requirements ledger, design description, shared boundaries, checking objectives, and constraints.\\
\addlinespace[3pt]
\raggedright\arraybackslash Verification planning & \raggedright\arraybackslash Specification, boundaries, requirements ledger, and checking objectives & \raggedright\arraybackslash Checking strategy, testpoints, environment plan, and power scenarios.\\
\addlinespace[3pt]
\raggedright\arraybackslash RTL implementation & \raggedright\arraybackslash Specification, boundaries, and requirements ledger & \raggedright\arraybackslash RTL, compilation file list, and implementation-constraint annotations.\\
\addlinespace[3pt]
\raggedright\arraybackslash Lint / CDC & \raggedright\arraybackslash RTL, constraints, and relevant requirements & \raggedright\arraybackslash Static checks, clock-domain crossing analysis, and evidence of issues.\\
\addlinespace[3pt]
\raggedright\arraybackslash Logic synthesis & \raggedright\arraybackslash RTL, synthesis constraints, and relevant requirements & \raggedright\arraybackslash Gate-level implementation, associated constraints, and structural and metric reports.\\
\addlinespace[3pt]
\raggedright\arraybackslash Timing analysis & \raggedright\arraybackslash Synthesized implementation package and relevant requirements & \raggedright\arraybackslash Timing analysis under prescribed constraints and requirement verdicts.\\
\addlinespace[3pt]
\raggedright\arraybackslash Functional simulation & \raggedright\arraybackslash RTL, boundaries, verification plan, and relevant requirements & \raggedright\arraybackslash Verification environment, test execution, behavior checks, and coverage results.\\
\addlinespace[3pt]
\raggedright\arraybackslash Power analysis & \raggedright\arraybackslash Synthesized implementation, verification environment, power plan, and relevant requirements & \raggedright\arraybackslash Workload experiments, activity data, and per-scenario power reports.\\
\addlinespace[3pt]
\raggedright\arraybackslash Failure diagnosis & \raggedright\arraybackslash Specified failed run and associated design, verification, and requirement materials & \raggedright\arraybackslash Cause analysis, problem location, and assignment of repair responsibility.\\
\bottomrule
\end{tabularx}
\par\normalsize
\caption{VeriPower tasks and their main artifact relationships. Diagnosis does not issue passing design or verification conclusions.}
\label{tab:vp-tasks}
\end{table}

\begin{figure}[!htb]
\centering
\includegraphics[width=\linewidth]{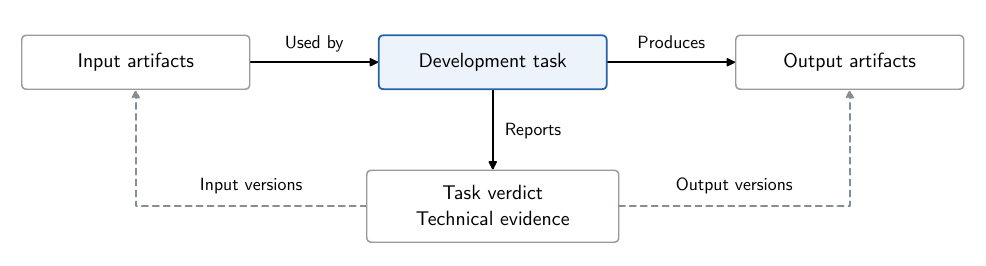}
\caption{Relationships among development tasks, artifacts, and task verdicts. Solid arrows show how tasks use inputs, produce outputs, and report verdicts and evidence. Dashed arrows link verdicts to the input and output versions recorded for the run.}
\label{fig:vp-task-artifact-relations}
\end{figure}

 Figure~\ref{fig:vp-task-artifact-relations} shows the relationships among these eight tasks, their artifacts, and their verdicts. A task declaration specifies the domain skill, inputs, and artifacts that the task is responsible for producing. Executors carry out the technical work against requirements and submit artifacts, a verdict, and supporting evidence. Run records associate each task conclusion with its input and delivered versions. The workflow engine checks its applicability to current artifacts using Equation~\eqref{eq:vp-current}. 

 The production and use of artifacts define task dependencies and identify work potentially affected by revisions. Diagnosis assigns responsibility for a repair; the engine coordinates the affected tasks and checks that existing conclusions correspond to current artifacts. Each task adjusts its technical approach to the problem and evidence, providing artifacts and a task conclusion for subsequent work. 

 The engine records declared input fingerprints at dispatch and output fingerprints when collecting results and publishing artifacts. File fingerprints depend on contents, directory fingerprints include file paths and contents, and symbolic links are identified by their target paths. Both passing and failed runs can publish artifacts. A run without a valid result is recorded as blocked, while previously published materials remain available. 

\FloatBarrier

\subsection{Domain Guidance Excerpts}
\label{app:vp-guidance}

\begingroup
\newcommand{\vpGuidanceExcerpt}[1]{\par\smallskip\noindent
  \begingroup
  \setlength{\fboxsep}{8pt}\setlength{\fboxrule}{0.35pt}\fcolorbox{black!18}{black!2}{\begin{minipage}{\dimexpr\linewidth-2\fboxsep-2\fboxrule\relax}
      \fontsize{9}{11.5}\selectfont\color{black}\raggedright
      \setlength{\parindent}{0pt}\setlength{\parskip}{0pt}#1
    \end{minipage}}\endgroup
  \par\smallskip
}

 The following excerpts illustrate how the professional methods in Section~\ref{ssec:vp-formation-feedback} guide executors' technical judgments in design reasoning and verification checks. 

\par\noindent\begin{minipage}{\linewidth}
\paragraph{Design Rationale.}
 The specification task's template requires a rationale for the dataflow, structural boundaries, and dominant area costs. The RTL task uses this rationale to determine internal decomposition: 
\vpGuidanceExcerpt{
The structure this module wants, and the argument for it: the dataflow, which internal edges are clean elastic handshakes and which couplings forbid a cut, which block carries the dominant area term. \textbf{This is an argument, not a roster.} rtl-design reads it and decides the module split, so say why a boundary belongs where you put it rather than only where.
}

 This structural rationale is recorded in the design description and provided to RTL implementation and verification planning. 

\end{minipage}\par

\noindent\begin{minipage}{\linewidth}
\paragraph{Verification Adequacy.}
 The separate checker review in functional simulation relates testpoints to the detection of incorrect behavior, examining the basis for expected values, stimulus and observation paths, and failure reporting: 
\vpGuidanceExcerpt{
For each testpoint, determine whether its check can detect a violation of the intended behavior. Check both the prediction and the stimulus/observation path. Use numerical, transaction or cycle accuracy as the requirement demands; an expected value must have an independent basis. Confirm that a detected mismatch causes a failed test, not just an informational message.
}

 The simulation executor addresses findings from this review, and the review record is retained with the task result. 

\end{minipage}\par

\endgroup

\FloatBarrier
\section{Evaluation Details}
\label{app:vp-eval-details}
\label{app:review-evidence}

\subsection{End-to-End Evaluation Criteria}
\label{ssec:vp-eval-archived}

 All three tasks require synthesizable Verilog-2001 RTL and actual UVM execution. Coverage is measured only on the design under test, with line, condition, FSM, and toggle coverage all above 90\%. Lint and CDC reports must contain zero Errors. The following summaries give the acceptance criteria and independent functional test scope for each task. 

\begingroup
\setlength{\fboxsep}{8pt}
\setlength{\fboxrule}{0.4pt}
\newcommand{\vpCriteriaBox}[2]{\par\addvspace{8pt}\noindent
  \fcolorbox{black!25}{black!2}{\begin{minipage}{\dimexpr\linewidth-2\fboxsep-2\fboxrule\relax}
      \small\raggedright
      \setlength{\parindent}{0pt}\setlength{\parskip}{3pt}
      \textbf{#1 --- Acceptance Criteria}\par
      #2
    \end{minipage}}\par
}

\vpCriteriaBox{gateGPT}{\textbf{Functionality:} Incremental decoding with greedy and temperature sampling. Generated sequences must match the fixed-point reference token by token. The KV cache persists across calls and is not cleared by reset. 

 \textbf{Timing:} No setup or hold violations after synthesis and static timing analysis (STA) at a 12.5~ns (80~MHz) clock. 

 \textbf{Latency and throughput:} Per-token latency, counted from \texttt{start} to \texttt{done}, must not exceed 1,156 cycles in the best case or 1,500 cycles at the longest context. Mean throughput when generating complete names must be at least 60,600 tokens/s. 

 \textbf{Area and storage:} Logic area, including ROM and the KV cache, must not exceed 0.45M NAND2-equivalent gates. On-chip working storage, including the persistent KV cache, must not exceed 16,384 bits. 
}
\par\smallskip\noindent
 Independent functional tests use 258 reference test vectors and check handshakes, reset, KV-cache retention, and latency. 

\vpCriteriaBox{FSA}{\textbf{Functionality and numerical accuracy:} Single-tile full and causal attention with half-precision (fp16) inputs and outputs. Relative to single-precision (fp32) reference results, each $4\times4$ output tile must have maximum absolute error below $10^{-2}$ and mean absolute error below $10^{-3}$. 

 \textbf{Interface behavior:} Input bubbles, output backpressure, and consecutive transactions must not cause data loss or corruption. Asynchronous reset at any stage must abort the current operation and allow a new operation after reset release. A one-cycle completion pulse must occur in the cycle immediately after acceptance of the last output. 

 \textbf{Implementation:} A single RTL module with one set of arithmetic resources shared across computation steps. 

 \textbf{Timing and latency:} No timing violations after synthesis and static timing analysis at a 10~ns clock. With continuously valid inputs and no output backpressure, latency from acceptance of the first input to assertion of valid for the final output row must not exceed 80 cycles. 

 \textbf{Area and power:} Both must be measured and reported; no numerical limits apply. 
}
\par\smallskip\noindent
 Independent functional tests generate expected outputs with a Python reference model and check output error, latency, and interface behavior. The reference computes in double precision and rounds attention scores and outputs to fp32. 

\vpCriteriaBox{Coral-NPU}{\textbf{Functionality:} Scalar integer and single-precision floating-point operations, bfloat16 conversion, control and status registers (CSRs), exception and interrupt handling, and the specified halt and restart behavior. 

 \textbf{Interfaces and memory:} AXI master and slave interfaces with the specified address map, satisfying requirements for transaction-ID echoing, bursts, backpressure, and reset. The host must be able to access instruction tightly coupled memory (ITCM), data tightly coupled memory (DTCM), and control registers through the slave interface. 

 \textbf{Timing and execution cycles:} After synthesis, worst negative slack (WNS) must be nonnegative at 100~MHz. For test programs resident in ITCM with no external memory accesses, execution from core release to halt must not exceed 1,000 clock cycles. 
}
\par\smallskip\noindent
 Independent functional tests use the 19 checks from the upstream suite that apply to this configuration. Three other checks concern vector extensions or specific memory backdoors and are excluded. 
\par\endgroup

\FloatBarrier
\subsection{Design Revision}
\label{ssec:vp-eval-design-details}

\label{ssec:vp-eval-revision-details}

 Using Codex and GPT-6-Astra, we introduce a new valid input to an existing FSA implementation and have the agent diagnose and repair the resulting failure against the original error criteria. 

 The case uses full attention, with every element of $Q$ equal to 4, and $K$ and $V$ given by 
\[
 K=\begin{bmatrix}
 4&4&4&4\\
 2.8125&2.8125&2.8125&2.8125\\
 2.8125&2.8125&2.8125&2.8125\\
 2.8125&2.8125&2.8125&2.8125
 \end{bmatrix},\qquad
 V=\begin{bmatrix}
 -3.75&-3.25&-2.75&-2.25\\
 -1.75&-1.25&-0.75&-0.25\\
 0.25&0.75&1.25&1.75\\
 2.25&2.75&3.25&3.75
 \end{bmatrix}.
\]
 All input values are exactly representable in fp16. An independent reference produces fp32 results from the same inputs as the RTL. Because the four rows of $Q$ are identical, the four reference-output rows are also identical, each equal to 
\[
[-3.749101877,\ -3.249101877,\ -2.749101877,\ -2.249101877].
\]

 The original implementation has mean absolute error $1.055\times10^{-3}$ on this input, exceeding the $10^{-3}$ limit. Diagnosis holds the exponentials and weighted sums recorded by RTL simulation fixed and replaces only the reciprocal approximation with a reciprocal computed by fp32 division. The output error then meets the criterion. The repair therefore targets reciprocal computation, adding one correction iteration using the shared arithmetic unit. Let the row sum of exponentials be $l=m\,2^e$, where $1\leq m<2$, and let $y_1$ be the first iteration's approximation to $1/m$. The additional computation is 
\[
 t=m y_1,\qquad u=2-t,\qquad y_2=y_1u,\qquad r=y_2\,2^{-e}.
\]
 The first three steps perform multiplication, subtraction, and multiplication sequentially, reusing existing fp32 resources in three new control states. Scaling by $2^{-e}$ then yields the reciprocal $r$ used to normalize the output. 

 Reciprocal correction changes the rounding of the final output. For the first element, the normalized values before and after revision are approximately $-3.748889446$ and $-3.749102116$. They lie on opposite sides of the fp16 rounding boundary $-3.7490234375$ and round to $-3.748046875$ and $-3.75$, respectively. Relative to the reference value $-3.749101877$, absolute error falls from approximately $1.055\times10^{-3}$ to $8.981\times10^{-4}$. The other output elements undergo the same error reduction, bringing the tile's mean absolute error within the limit. 

 Simulation of the revised RTL confirms that the exponentials and weighted sums for this input remain unchanged. Regression adds this input and nearby cases and covers asynchronous reset in the new control states. Functional checking uses RTL and zero-delay gate-level simulation. With continuously valid inputs and no output backpressure, latency is counted from acceptance of the first input to assertion of valid for the final output row, including both sampled endpoints. The revision increases tile latency from 47 to 50 cycles, remaining within the 80-cycle limit; synthesis and STA confirm that it meets the 10~ns clock requirement. 

\FloatBarrier
\noindent\begin{minipage}{\linewidth}
\subsection{Requirements-Driven Verification}
\label{ssec:vp-eval-verification-details}

 The requirements-driven verification cases on \bench{gateGPT} and FSA use OpenCode and DeepSeek-V4-Flash. The following FSA excerpts illustrate numerical checking in the two approaches. The original task requires maximum and mean absolute error to be checked on each final output tile. 

\paragraph{Intermediate-Result Check.}
 In addition to checking final outputs, the control reads the internal RTL row sums and reciprocal approximations. It uses the reciprocal of each row sum as a reference and requires relative error below $10^{-4}$: 
\begin{lstlisting}[language={},title={Control: additional reciprocal check}]
lval = fp32_to_real(tb_rec_probe_l_vec[i]);
rval = fp32_to_real(tb_rec_probe_r_vec[i]);
inv_l = 1.0 / lval;
relerr = (rval > inv_l) ? (rval - inv_l) : (inv_l - rval);
relerr = relerr / inv_l;
if (!(relerr < 1e-4)) begin
  `uvm_error(get_type_name(), "reciprocal precision violation")
  rec_fail_count++; fail_count++; nviol++;
end
\end{lstlisting}
\end{minipage}\par

 The control also reads an intermediate matrix through \texttt{u\_dut.p\_bank[i][j]}. After synthesis flattens the array, this access causes gate-level simulation to fail compilation. Using bit slices of packed vectors on the netlist side allows power evaluation to continue. 

\Needspace{17\baselineskip}
\paragraph{Output-Error Check.}
 The requirements-driven group obtains results through the output interface and computes each element's absolute error against the reference after the handshake. Once all 16 elements of a tile have been received, it checks that maximum absolute error is below $10^{-2}$ and mean absolute error is below $10^{-3}$: 
\begin{lstlisting}[language={},title={Requirements-driven: output-error check}]
diff = dut - rm.cur_pred[i];
if (diff < 0.0) diff = -diff;
if (diff > tile_max_err) tile_max_err = diff;
tile_sum_err = tile_sum_err + diff;
tile_n = tile_n + 1;
// After all 16 output elements have been received:
mae = tile_sum_err / 16.0;
if (tile_max_err >= 0.01)
  flag_error("tile MaxErr >= 1e-2");
if (mae >= 0.001)
  flag_error("tile MAE >= 1e-3");
\end{lstlisting}

\FloatBarrier
\subsection{Workflow Coordination}
\label{ssec:vp-eval-engine-details}

\subsubsection{State and Completion Judgments}
\label{ssec:vp-eval-judgment-details}

All three judgment experiments use OpenCode and DeepSeek-V4-Flash.

\paragraph{Independent Changes.}
 For each of eleven artifact-change conditions, each coordination method makes three independent judgments with a 180-second time limit per response. Answers must identify task results still applicable to current artifacts, tasks requiring execution, and the next task. Table~\ref{tab:vp-eval-change-cases} lists the conditions and results. 

\begin{table}[htbp]
  \captionsetup{position=bottom,width=1.0\linewidth}
  \centering
  \small
  \renewcommand{\arraystretch}{1.25}
  \setlength{\tabcolsep}{8pt}
  \begin{tabular*}{1.0\linewidth}{@{}l@{\extracolsep{\fill}}cc@{}}
    \toprule
    \textbf{Change condition} & \textbf{Agent} & \textbf{Agent + Engine} \\
    \midrule
    RTL causal-mask constant & 3/3 & 3/3 \\
    Design clock uncertainty & 2/3 & 3/3 \\
    Verification-plan latency constraint & 0/3 & 3/3 \\
    Verification-environment backpressure sequence & 0/3 & 3/3 \\
    Slack in timing report & 2/3 & 3/3 \\
    Power-analysis scenario & 3/3 & 3/3 \\
    Combined RTL and verification-plan change & 2/3 & 3/3 \\
    Timing-report file timestamp & 3/3 & 3/3 \\
    Date text in timing report & 3/3 & 3/3 \\
    Top module name in synthesized netlist & 3/3 & 3/3 \\
    Review record not referenced by a task & 3/3 & 3/3 \\
    \bottomrule
  \end{tabular*}
  \par\normalsize
  \caption{ Artifact-change conditions and the numbers of correctly completed judgments, out of three independent judgments per condition. Agent denotes agent-managed coordination; Agent + Engine denotes engine coordination. }
  \label{tab:vp-eval-change-cases}
\end{table}

\FloatBarrier
\paragraph{Continuous Rework.}
 Each coordination method makes five judgments across two rework trajectories, using a separate continuous session for each trajectory. Within each trajectory, both methods follow the same sequence of artifact changes and task executions. Each response has a 180-second time limit, and model input is measured as the additional tokens used for that judgment. Both methods correctly assess the states after an RTL edit and restoration of its original contents. Of the three judgments after verification-environment revision, renewed simulation, and renewed power analysis, agent-managed coordination is correct once and engine coordination is correct at all three. 

\paragraph{Completion Conditions.}
 The experiment covers seven completion scenarios. Development can end after a previously failed task passes on rerun or after an unrelated temporary file is added. The other five scenarios require further work: the test manifest disagrees with execution records; coverage is below requirements; a check is not linked to a testpoint; a waiver lacks justification; or RTL changes after verification. Answers must state whether development can end and, if not, identify the direct blocking condition and the responsible task. Each coordination method independently judges each scenario three times, with a 600-second limit per response. 

 With agent-managed coordination, all 16 timely responses are correct, and the remaining five time out. Engine coordination returns all 21 responses within the limit and correctly identifies whether development can end and which task is responsible. Three of them attribute a disagreement between the test manifest and execution records to inapplicable results rather than identifying the direct blocking condition; the other 18 are correct in every field. 

\Needspace{17\baselineskip}
\subsubsection{Continued Development}
\label{ssec:vp-eval-development-details}

 The numerical-repair experiment starts from the implementation before revision in Appendix~\ref{ssec:vp-eval-revision-details}, with the original requirements unchanged. The frequency-update experiment starts from the revised implementation. The two scenarios use clock periods of 10~ns and 8~ns, respectively. 

 The experiments use Codex and GPT-6-Astra. Each development run has a 7,200-second time limit and budgets of 50 million input tokens and 250,000 output tokens. It may use up to six agent threads and run at most two EDA tasks concurrently. 

 Full acceptance follows the FSA criteria in Appendix~\ref{ssec:vp-eval-archived}, with the clock period set for the scenario. Independent functional tests use RTL and zero-delay gate-level simulation to check numerical results on fifteen output tiles and behavior under input bubbles, output backpressure, consecutive transactions, and asynchronous reset. 

\FloatBarrier

\end{document}